\documentclass[a4paper,11pt]{article}
\usepackage{jheppub}
\usepackage{booktabs}
\renewcommand{\thesection}{\arabic{section}}

\makeatletter
\renewcommand{\p@subsection}{}
\renewcommand{\p@subsubsection}{}
\makeatother
\usepackage{amsmath,amssymb,mathtools}
\usepackage{array}
\allowdisplaybreaks
\usepackage{slashed}
\usepackage{physics}
\usepackage{enumitem}
\usepackage{cancel}
\usepackage{graphicx}
\usepackage{xcolor}
\usepackage{comment}
\usepackage{tikz}
\usetikzlibrary{decorations.pathmorphing}
\usepackage[final,activate={true,nocompatibility},expansion=false]{microtype}
\hypersetup{hypertexnames=false,linkcolor=blue!70!black,citecolor=blue!70!black,urlcolor=blue!70!black}
\renewcommand*{\backref}[1]{}
\usepackage{url}

\renewcommand{\Tr}{\operatorname{Tr}}

\usepackage[most]{tcolorbox}
\newtcolorbox{computation}[1][]{%
    enhanced,
    breakable,
    colback=gray!5,
    colframe=gray!50,
    fonttitle=\bfseries,
    title={Detailed Computation},
    #1
}

\definecolor{swcol}{rgb}{0.0,0.42,0.50}

\usepackage{float}
\usepackage{refcount}
\usepackage{orcidlink}

\begin{document}
\title{The $U(1)$--$\theta$ Tension and Infrared Dynamics of a Fermionic $CP^{N-1}$ Model}

\author[a,b]{P.~Di Vecchia\,\orcidlink{0000-0002-7672-9688},}
\author[c,d,e]{F.~Sannino\,\orcidlink{0000-0003-2361-5326},}
\author[f,g]{G.~Veneziano\,\orcidlink{0000-0003-3114-4894}}
\author[h]{and S.~Yankielowicz\,\orcidlink{0009-0004-6452-648X}}

\affiliation[a]{Nordita, KTH Royal Institute of Technology and Stockholm University,
  Hannes Alfv\'ens v\"ag 12, SE-106 91 Stockholm, Sweden}
\affiliation[b]{The Niels Bohr Institute, University of Copenhagen, Blegdamsvej 17, DK-2100 Copenhagen \O, Denmark}
\affiliation[c]{$\hbar$QTC, Quantum Theory Center, \& Danish Institute for Advanced Study (Danish IAS),
  University of Southern Denmark, Campusvej 55, DK-5230 Odense M, Denmark}
\affiliation[d]{Dipt.\ di Fisica ``E.~Pancini'', Universit\`a di Napoli Federico II,
  Via Cintia, 80126 Napoli, Italy}
\affiliation[e]{Institute for Particle Physics Phenomenology (IPPP), Department of Physics, Durham University, Durham DH1 3LE, United Kingdom}
\affiliation[f]{Theoretical Physics Department, CERN, CH-1211 Geneva 23, Switzerland}
\affiliation[g]{Coll\`ege de France, 11 place Marcelin-Berthelot, F-75005 Paris, France}
\affiliation[h]{School of Physics and Astronomy, Tel Aviv University,
  Ramat Aviv, 69978 Tel Aviv, Israel}

\emailAdd{paolo.divecchia@su.se}
\emailAdd{sannino@qtc.sdu.dk}
\emailAdd{gabriele.veneziano@cern.ch}
\emailAdd{shimonya@tauex.tau.ac.il}

\abstract{
We discuss the interplay of the axial anomaly, the $\theta$ angle and chiral symmetry in a two-dimensional
$CP^{N-1}$ model with $N_g$ generations of $N_f$ flavours of fermions and an attractive four-fermion interaction, a theory that shares with QCD the $U(1)$
problem, a counterpart of the strong-CP problem and $\theta$ dependence.  We do so by integrating out the fundamental fields at large but finite $N$ and
identifying the infrared theory as the $SU(N_f)_{N_g}$ Wess--Zumino--Witten model deformed by the fermion mass.
We first show that the anomaly gives the pseudoscalar singlet the mass $m_{\eta'}^2=12N_gN_fm^2/N$, with $m$ the mass of the $z$ quanta, and screens
$\theta$ in the chiral limit, while the continuous chiral symmetry stays unbroken with no condensate.  We then show that a fermion
mass generates a single scale $M_{\pi}\propto m_f^{1/(2-\Delta)}$, with $\Delta=(N_f^2-1)/[N_f(N_g+N_f)]$ the dimension
of the chiral order parameter, and that the vacuum energy and the topological susceptibility scale as
$m_f^{2/(2-\Delta)}$, with no term linear in $m_f$, up to a crossover mass above which the singlet does not decouple.  The tension between the solution of the $U(1)$ problem and the absence of C violation at nonzero $\theta$, the two-dimensional counterpart of the $U(1)$--CP tension of QCD, emerges without a condensate.  For two flavours and more than one generation we find, at leading order in the light mass and within the large-$N$ branch description, a first-order C-breaking transition at $\theta=\pi$.  As $N_g\to\infty$, $\Delta\to0$ and the QCD powers,
$M_{\pi}^2\propto m_f$ and $\chi_t\propto m_f$, are recovered.

}

\notoc
\compress

\maketitle
\newpage
\tableofcontents
\newpage
\section{Introduction}
\label{sec:intro}

Quantum Chromodynamics is an asymptotically free gauge theory whose non-perturbative dynamics weave
together dimensional transmutation, confinement, a non-trivial topological vacuum and the anomalous
breaking of the singlet axial symmetry.  The $\theta$ angle, the topological charge density and the
$U(1)_A$ anomaly are bound together in the resolution of the $U(1)$ problem and in the
Witten--Veneziano relation~\cite{Witten:1979vv,Veneziano:1979ec}; for the effective-field-theory
approach to strong CP, the $\eta'$ and the QCD axion see~\cite{Sannino:2026wgx}.  For nonzero quark masses and in the absence of an axion, the same ingredients place the two problems in tension: suppressing the vacuum response to a nonzero $\theta$ by suppressing the anomaly conflicts with the anomalous contribution required to solve the $U(1)$ problem~\cite{DiVecchia:2026mrz}.  In four dimensions these questions are answered
mostly on the lattice~\cite{DelDebbio:2006yuf,Bonati:2015vqz,Bonati:2016tvi}.  A two-dimensional theory with the anomaly, the $\theta$ angle and the chiral
sector under analytic control shows how general the tension is.  In two dimensions the topological density is odd under C and under P and even under CP, so that $\theta$ violates C and conserves CP.  The tension is then between the $U(1)$ problem and C violation, and we refer to it as the $U(1)$--$\theta$ tension.

The two-dimensional $CP^{N-1}$ model~\cite{DAdda:1978vbw,Witten:1978bc,Eichenherr:1978qa} is asymptotically
free, generates a mass scale, has topological sectors and a $\theta$ angle, and admits a controlled
large-$N$ expansion.  With fermions~\cite{Witten:1978bc,Riva:1980wq} it shares with QCD the axial
anomaly, the $U(1)$ problem and the $\theta$ angle.  One qualitative difference remains: in two
dimensions a continuous symmetry cannot break spontaneously~\cite{Coleman:1973ci,Mermin:1966fe}, and
there are no Goldstone bosons.  What replaces them is an interacting conformal field theory.

We take $N_g$ generations of $N_f$ flavours of fermions, coupled to the composite gauge field of the
$z^i$, with a chirally invariant four-fermion interaction of strength $g$, Section~\ref{sec:CPN}.  The
integer $N$ controls the topological sector, $N_g$ multiplies the fermion determinant and is the level of
the Wess--Zumino term, and $N_f$ counts the flavours.  In QCD the number of colours sets both the topological large-$N_c$
expansion and the coefficient of the Wess--Zumino term; here $N$ and $N_g$ separate the two, and $N_g$ at fixed $N_f$
labels a family of infrared conformal theories whose mass exponents approach those of QCD as $N_g\to\infty$.  The analysis is controlled in the window
$2\le N_f\ll N_g$, $N_gN_f\ll N$.  For $g>0$ the four-fermion interaction generates the constituent fermion mass $M$,
and the light-mass regime is $M_{\pi}\ll m_{\eta'}\ll\min(M,m)$, with $M_{\pi}$ the scale generated by the fermion mass and $m$ the mass of the $z$ quanta; the induced photon becomes the $\eta'$, Section~\ref{sec:etap}.

Integrating out the fundamental fields gives an effective Lagrangian for the topological charge density
$Q$ and the chiral composite $\Sigma$, with the determinants evaluated for constant backgrounds and
completed by the kinetic and Wess--Zumino terms that the same fermion determinant generates,
Section~\ref{sec:IR}.  The singlet phase of $\Sigma$ is tied to $\theta$ by the anomaly, its modulus is
the constituent mass, and its $SU(N_f)$ orientation is the field of the infrared conformal theory.  A
fermion mass is then a relevant deformation of that theory, and hyperscaling fixes its consequences.

The effective Lagrangian recovers the known properties of the theory.  The anomaly enters through
$\theta_{\rm eff}=\theta-N_gN_f\alpha$, with $\alpha$ the singlet phase, and gives the singlet pseudoscalar
the mass $m_{\eta'}^2=4\pi N_gN_f\chi_t^{\rm bos}=12N_gN_fm^2/N$, Eq.~\eqref{eq:WV-mass}: the two-dimensional
Witten--Veneziano relation~\cite{Witten:1978bc} and the Schwinger mass of the induced photon, Section~\ref{sec:etap}.
Without fermions the vacuum energy is $\tfrac12\chi_t^{\rm bos}\theta^2[1-\tfrac{27}{5}\theta^2/N^2+\dots]$, with
$\chi_t^{\rm bos}=3m^2/\pi N$, Eq.~\eqref{eq:Ebos}, as in the large-$N$
literature~\cite{Campostrini:1991kv,Vicari:2008jw}; at $m_f=0$, $\theta$ is screened, the contact term of
$\langle QQ\rangle$ being cancelled by the $\eta'$ pole~\cite{DAdda:1978dle,Witten:1979vv,Veneziano:1979ec},
Section~\ref{sec:topo}.  At $(N_f,N_g)=(2,1)$ and $g=0$ the light sector is the two-flavour Schwinger model, and its known strong-coupling
results~\cite{Coleman:1976uz,Smilga:1996pi,Dempsey:2023gib,Cuomo:2026kmy} are recovered: the sine-Gordon spectrum,
$M_{\pi}=2.008\,e^{1/3}m_f^{2/3}$, with $e$ the gauge coupling, Eq.~\eqref{eq:Mpi-exact}, and the exponentially small gap at $\theta=\pi$,
Sections~\ref{sec:twoflavour} and~\ref{sec:theta-pi}.

Our main new results are the following.
\begin{itemize}
\item For $g>0$ the four-fermion interaction, a sum of $SU(N_g)$ and $U(1)$ current--current terms,
Eq.~\eqref{eq:fierz}, gaps the generation sector, and the anomaly gaps the singlet: the light theory is the
$SU(N_f)_{N_g}$ Wess--Zumino--Witten conformal field theory, Section~\ref{sec:fixedpoint}.  This non-singlet sector is
that of two-dimensional QCD with gauge group $U(N_g)$ and $N_f$ flavours~\cite{Delmastro:2021otj}, and the gapping of the
generation sector is that of the generalised Gross--Neveu model~\cite{Affleck:1985wa}; what is new is the coupling to the
$CP^{N-1}$ sector, whose anomaly gaps the singlet.  Continuous chiral symmetry is
unbroken, with no condensate and no Goldstone bosons, and the chiral order parameter $g_f$ has dimension
$\Delta=(N_f^2-1)/[N_f(N_g+N_f)]$, Eq.~\eqref{eq:Delta}, as in two-dimensional QCD with $N_g$ colours~\cite{Gepner:1984au}.  For $N_g>1$, for attractive four-fermion coupling and within the large-$N_g$ limit, the independent discrete axial symmetry $\mathbb Z_{N_g}$ is spontaneously broken at $m_f=0$, with order parameter $\det\Sigma$, Section~\ref{sec:symm}.
\item The Witten--Veneziano relation and the screening of $\theta$ hold although continuous chiral symmetry is unbroken,
Section~\ref{sec:QCD-comparison}.  Unlike in QCD, the pseudoscalar bilinear $\bar\psi i\gamma_5\psi$ does not create the $\eta'$
at $m_f=0$, Appendix~\ref{app:pole}.
\item A fermion mass generates a single scale $M_{\pi}\propto M\,(N_gm_f/gM)^{\nu_m}(m_{\eta'}/M)^{\nu_m/N_gN_f}$,
$\nu_m=1/(2-\Delta)$, Eq.~\eqref{eq:Mstar}, which carries the constituent mass and the $\eta'$ mass; at $N_g=1$
the exponent is $N_f/(N_f+1)$, as in the multi-flavour Schwinger model~\cite{Hetrick:1995yx,Smilga:1996pi}, and in Ref.~\cite{Gepner:1984au}.  The
vacuum energy goes as $m_f^{2\nu_m}$, with no term linear in $m_f$, Eq.~\eqref{eq:Mstar-gamma}, and the
condensate vanishes as $m_f^{\nu_m\Delta}$, Section~\ref{sec:hyper}.
\item With light fermions the topological susceptibility is $\chi_t=2\nu_maM_{\pi}^2/(N_gN_f)^2\propto m_f^{2/(2-\Delta)}$ for $N_f=2$, and with the same power of $m_f$ for $N_f\geq3$,
Eq.~\eqref{eq:tension-model}, and the $\theta$ dependence has $N_g$ branches.  For $N_f\geq3$, $\Tr g_f$ is complex and its real and
imaginary parts both contribute to the curvature of the vacuum energy, with the same power of $m_f$; the curvature does not vanish for
$N_g\to\infty$, where it takes its classical value, and we do not expect a cancellation at finite $N_g$.  The two curvatures add in series as
in QCD~\cite{DiVecchia:2026mrz}: the $U(1)$--$\theta$ tension holds without a condensate, Section~\ref{sec:theta-light-sec}.
\item Above the crossover mass $m_f^\times$, with $N_gm_f^\times/gM\sim(m_{\eta'}/M)^{1+\Delta[h_g]}$, the singlet does not decouple,
$M_{\pi}\propto(m_fM^{\Delta[h_g]})^{1/(1+\Delta[h_g])}$, as in two-dimensional QCD at strong coupling~\cite{Gepner:1984au,Date:1986xe,Frishman:1987cx}, and $\chi_t\to\chi_t^{\rm bos}$.  Since $m_{\eta'}^2\propto1/N$, the limits
$N\to\infty$ and $m_f\to0$ do not commute, as $N_g\to\infty$ and $m_f\to0$ do not for the condensate,
Section~\ref{sec:cross-order}.  At $N_g=1$ this is the passage from strong to weak coupling of the Schwinger
model~\cite{Coleman:1976uz,Cuomo:2026kmy}.
\item For $N_f=2$ and $N_g>1$ there is, at leading order in the light mass and within the large-$N$ branch description, a first-order C-breaking transition at $\theta=\pi$, with a jump
$2\pi\chi_t$ in $\partial E/\partial\theta$, up to corrections of order $(N_gN_f)^{-2}$, Eq.~\eqref{eq:jump}.
\end{itemize}

The $CP^{N-1}$ model has been studied along several lines.  The large-$N$
expansion~\cite{DAdda:1978vbw,Witten:1978bc,Eichenherr:1978qa} established the confinement of the $z^i$,
the dynamically generated photon and mass gap, and the leading topological susceptibility; its
fermionic extension~\cite{Riva:1980wq} added a mesonic chiral sector.  Lattice
simulations~\cite{Vicari:1992jy,Bonanno:2018xtd,Berni:2019bch,Berni:2020ebn} test the $1/N$ expansion of the
susceptibility~\cite{Campostrini:1991kv,Rossi:2016uce} and measure its $\theta$ dependence from small to large $N$,
including its divergence at \mbox{$N=2$}~\cite{Bonanno:2022dru}.  For \mbox{$N=2$}, where $CP^1$ is the $O(3)$ $\sigma$-model, simulations at imaginary $\theta$
support the conjecture that the gap closes at $\theta=\pi$, where the model becomes the $SU(2)_1$ conformal
theory~\cite{Affleck:1985wb,Alles:2007br,Alles:2014tta}, in contrast with large $N$, where two branches are degenerate at $\theta=\pi$ and C is spontaneously broken~\cite{Witten:1978bc,Komargodski:2017dmc}.  Semiclassical and resurgent analyses on
$\mathbb R\times\mathbb S^1$~\cite{Dunne:2012ae,Dunne:2012zk} resum the instanton and bion tower at weak
coupling.  Non-abelian bosonisation and the Wess--Zumino--Witten fixed
point~\cite{Witten:1983ar,Knizhnik:1984nr} describe free fermions in the infrared, and the two-flavour
Schwinger model has recently been studied in detail~\cite{Dempsey:2023gib,Cuomo:2026kmy}, and the $\theta$
dependence has been computed with tensor networks for one~\cite{Funcke:2019zna} and
two~\cite{Itou:2024psm} flavours.  Here these lines
meet in one effective Lagrangian for the topological density and the chiral composites.

Section~\ref{sec:CPN} gives the model and the four-fermion interaction as a product of currents;
Section~\ref{sec:symm} the global symmetries, the anomalies and the action of C, P and CP;
Section~\ref{sec:IR} the effective Lagrangian and the infrared conformal theory.  Section~\ref{sec:etap}
derives the $\eta'$ mass and Section~\ref{sec:topo} the $\theta$ dependence and its screening.
Section~\ref{sec:mass} adds the fermion mass to the infrared theory, Section~\ref{sec:hyper} works out its
scale by hyperscaling, and Section~\ref{sec:theta-light-sec} the vacuum, the susceptibility, the
$U(1)$--$\theta$ tension, the crossover between small and large fermion masses and the comparison with QCD.  Section~\ref{sec:twoflavour} treats two flavours, Section~\ref{sec:theta-pi} the physics
at $\theta=\pi$, and Section~\ref{sec:conclusions} concludes with a dictionary between the model and QCD.  Appendix~\ref{app:pole} gives the
spectral properties of the pseudoscalar bilinear.

\section{The Fermionic $CP^{N-1}$ Model}
\label{sec:CPN}

{Introduced in the late
1970s~\cite{DAdda:1978vbw,Witten:1978bc,Eichenherr:1978qa} as a
two-dimensional non-linear sigma model with target $CP^{N-1}$, the model
reproduces in two dimensions the dynamical features that make four-dimensional
non-Abelian gauge theories hard: asymptotic freedom, dimensional transmutation
with a mass gap, instantons carrying a topological charge, and a
$\theta$-vacuum~\cite{Novikov:1984ac,Vicari:2008jw}.
The large-$N$ expansion~\cite{DAdda:1978vbw,Witten:1978bc} shows that the
bosonic model confines its elementary fields $z^i$, generates a dynamical
photon~\cite{Haber:1980uy,Rabinovici:2011jj}
and a mass gap, and fixes the topological susceptibility and the
$\theta$-dependence of the vacuum energy at leading order in $1/N$.  Fermions~\cite{Witten:1978bc,Riva:1980wq} add a chiral structure parallel to QCD with
$N_f$ light flavours: the anomalous Ward identity
$\partial_\mu(i \bar\psi\gamma^\mu\gamma_5\psi)=2N_fN_g Q$ and a chiral symmetry that is
almost spontaneously broken~\cite{Witten:1978qu}, which makes the model a reference point for the
Witten--Veneziano mechanism~\cite{Witten:1979vv,Veneziano:1979ec}.  It has since
been revisited as a laboratory for resurgent
trans-series~\cite{Dunne:2012ae,Dunne:2012zk}, as a lattice
benchmark for the topological charge~\cite{Berg:1981er}, the strong-coupling
expansion~\cite{Rabinovici:1980dn}, the spectrum and the confining potential~\cite{Irving:1991gy} and simulation
algorithms~\cite{Flynn:2015uma}, and in supersymmetric and
topological contexts~\cite{Witten:1993yc}.  What has been missing is a
derivation that follows the model from its ultraviolet definition
to the infrared, identifies the low-energy theory as a conformal field theory,
the $SU(N_f)_{N_g}$ Wess--Zumino--Witten model with the singlet gapped by the
anomaly into a massive pseudoscalar, dubbed $\eta'$ by analogy with QCD, whose mass is set by the topological susceptibility of the
confining bosonic sector, and the generation sector gapped by the four-fermion
interaction, and reads off from that fixed point the $\theta$-dependence and the
dependence on the light fermion masses.  This is what the present work does.}

{The manifold $CP^{N-1}$ is the complex projective space obtained from
$\mathbb{C}^N\setminus\{0\}$ by the identification $z_i\equiv\lambda z_i$,
realised as the coset}
\begin{equation}
CP^{N-1} = \frac{SU(N)}{S(U(N-1)\times U(1))} = \frac{S^{2N-1}}{U(1)}\,.
\label{eq:CPN-coset}
\end{equation}
{Its K\"ahler two-form generates the non-trivial class
$H^2(CP^{N-1},\mathbb{Z})\cong\mathbb{Z}$, which is ultimately what quantises the
topological charge. }  In the field-theory realisation the model carries $N$
complex scalars $z^i(x)$ with the $U(1)$ gauge invariance
$z^i\to e^{i\omega(x)}z^i$ and the constraint $|z|^2 = N/(2f)$.
It also carries $N_g$ generations of Dirac fermions with $N_f$ flavours each,
$\psi^{aA}$ with flavour index $a=1,\dots,N_f$ and generation index $A=1,\dots,N_g$, and four
auxiliary fields without kinetic terms: a real vector $A_\mu$, the gauge field of the $U(1)$; a
Lagrange multiplier $B$ for the constraint; and scalars $\phi^r$ and pseudoscalars $\phi_5^r$,
$r=0,\dots,N_f^2-1$, along the generators $\lambda^r$ of $U(N_f)$.
{The topological charge is integer, classified by $\pi_2(CP^{N-1})\cong\mathbb{Z}$,
 with density $Q(x)$ normalised so that $\int d^2x\,Q\in\mathbb{Z}$.  The coupling
$f$ is held fixed as $N\to\infty$, the classical action scales as $N/f$, and the
parallel with the 't~Hooft expansion of QCD~\cite{tHooft:1973alw} is exact at
this level.}

\label{sec:generating}

The fields couple to $A_\mu$ through the covariant derivatives
\begin{equation}
D_\mu z_i \;=\; \partial_\mu z_i - \frac{i\,A_\mu}{\sqrt{N}}\,z_i\,,
\qquad
D_\mu \psi \;=\; \partial_\mu \psi + \frac{i\,A_\mu}{\sqrt{N}}\,\psi\,,
\label{eq:Dlin}
\end{equation}
so that $z$ and $\psi$ carry opposite charges: the gauge transformation is $z\to e^{i\omega}z$,
$\psi\to e^{-i\omega}\psi$, $A_\mu\to A_\mu+\sqrt N\,\partial_\mu\omega$.  The field strength
\begin{equation}
F \;\equiv\; \frac{1}{\sqrt{N}}\,\varepsilon_{\mu\nu}\partial_\mu A_\nu
\;=\; 2\pi\,Q\,,
\label{eq:Fdef}
\end{equation}
{has a well-defined large-$N$ limit and integer charge
$\tfrac{1}{2\pi}\int d^2x\,F\in\mathbb Z$.}
We work in Euclidean space with
\begin{equation}
\{\gamma_\mu,\gamma_\nu\}=2\delta_{\mu\nu}\,,\quad
\gamma^0=\begin{pmatrix}0&-i\\i&0\end{pmatrix}\,,\quad
\gamma^1=\begin{pmatrix}0&1\\1&0\end{pmatrix}\,,\quad
i\gamma_5 = i\gamma^0\gamma^1 = \begin{pmatrix}1&0\\0&-1\end{pmatrix}\,.
\label{eq:gamma}
\end{equation}
The model is defined by the Lagrangian
\begin{align}
\mathcal{L}_{\rm lin} &= \overline{D_\mu z^i}D_\mu z^i + B\Big(\bar z^iz^i-\frac{N}{2f}\Big)
    + \bar\psi^{\,aA}\bigl(\gamma^\mu D_\mu-m_f\bigr)\psi^{aA}
    -\frac{1}{\sqrt{N_g}}\bar\psi^{\,aA}\lambda^r_{ab}\bigl(\phi^r+\gamma_5\phi_5^r\bigr)\psi^{bA}
\nonumber\\
&\quad + \frac{1}{2g}\bigl(\phi^r\phi^r+\phi_5^r\phi_5^r\bigr)\,,
\label{eq:L-lin}
\end{align}
with $i=1,\dots,N$, $a,b=1,\dots,N_f$, $A=1,\dots,N_g$, $r=0,\dots,N_f^2-1$, repeated indices summed and spinor
indices suppressed, quadratic in $z$ and bilinear in $\psi,\bar\psi$, together with the topological term $i\theta Q$.
The partition function is
\begin{equation}
Z(\theta)=
\int \mathcal Dz\,\mathcal D\bar\psi\,\mathcal D\psi\,
\mathcal DA_\mu\,\mathcal DB\,\mathcal D\phi\,\mathcal D\phi_5\;
\exp\!\left[-\int d^2x\,
\bigl(\mathcal L_{\rm lin}+i\theta Q\bigr)\right].
\label{eq:Ztheta}
\end{equation}
The auxiliary fields have no kinetic terms, and integrating them out gives a Lagrangian of $z$ and $\psi$
alone.  The multiplier $B$ imposes the constraint $|z|^2=N/2f$.  The field $A_\mu$ is set to a multiple of
the sum of the currents of $z$ and $\psi$, so that the connection in~\eqref{eq:Dlin} contains the fermion
current.  The fields $\phi^r$ and $\phi_5^r$ give the four-fermion interaction
$-\tfrac{g}{2N_g}\bigl[(\bar\psi\lambda^r\psi)^2+(\bar\psi\gamma_5\lambda^r\psi)^2\bigr]$. In this form all fermion bilinears are generation singlets.
However, in two dimensions each
chirality has one component, and a Fierz rearrangement, with the completeness relation
$\sum_r\lambda^r_{ab}\lambda^r_{cd}=\delta_{ad}\delta_{bc}$, turns the four-fermion interaction into a product of flavour-singlet currents,
\begin{equation}
-\frac{g}{2N_g}\left[(\bar\psi\lambda^r\psi)^2+(\bar\psi\gamma_5\lambda^r\psi)^2\right]
=\frac{g}{2N_g}\,J_\mu^{AB}J_\mu^{BA}
=\frac{g}{2N_g}\,J_\mu^{\hat a}J_\mu^{\hat a}+\frac{g}{2N_g^2}\,J_\mu J_\mu\,,
\label{eq:fierz}
\end{equation}
where $J_\mu^{AB}=\sum_a\bar\psi^{\,aA}\gamma_\mu\psi^{aB}$ are the generation currents,
$J^{\hat a}_\mu=\bar\psi\gamma_\mu t^{\hat a}\psi$ their $SU(N_g)$ part, with $\Tr(t^{\hat a}t^{\hat b})=\delta^{\hat a\hat b}$,
and $J_\mu=\bar\psi\gamma_\mu\psi$ the $U(1)$ current.  Flavour enters only through the sum over $a$, so the
interaction is invariant under $SU(N_f)_L\times SU(N_f)_R$: its $SU(N_g)$ part generates the constituent
mass, and its $U(1)$ part is discussed in Section~\ref{sec:fixedpoint}.
Here the
$U(N_f)$ generators satisfy $\Tr(\lambda^r\lambda^s)=\delta^{rs}$, so that $\lambda^0=\mathbf 1_{N_f}/\sqrt{N_f}$, and all generators of $U(N_f)$, $SU(N_f)$ and $SU(N_g)$ are normalised in this way; $m_f$ is the
explicit Dirac mass; and $g$ is the coupling of the four-fermion interaction.
Fermion bilinears written without indices are summed over flavour and generation indices.
The scalar and pseudoscalar auxiliaries couple to the fermions only through the complex flavour
matrix
\begin{align}
&\Sigma\equiv\frac{1}{\sqrt{N_g}}\,\lambda^r(\phi^r-i\phi_5^r)\,,\qquad P_\pm=\tfrac12(1\pm i\gamma_5)\,,\qquad
\frac{1}{2g}\bigl(\phi^r\phi^r+\phi_5^r\phi_5^r\bigr)=\frac{N_g}{2g}\Tr\Sigma^\dagger\Sigma\,,
\nonumber\\
&\frac{1}{\sqrt{N_g}}\,\bar\psi\,\lambda^r\bigl(\phi^r+\gamma_5\phi_5^r\bigr)\psi
=\bar\psi\bigl(P_+\Sigma+P_-\Sigma^\dagger\bigr)\psi
=\overline{\psi}_R^{\,aA}\,\Sigma_{ab}\,\psi_L^{bA}+\overline{\psi}_L^{\,aA}\,\Sigma^\dagger_{ab}\,\psi_R^{bA}\,,
\label{eq:Udef}
\end{align}
with $\psi_{L}=P_{+}\psi$, $\psi_R=P_-\psi$, $\overline{\psi}_R\equiv\bar\psi P_+$ and $\overline{\psi}_L\equiv\bar\psi P_-$,
which couples as the mass $m_f$ does: $\Sigma$ to the left-handed and $\Sigma^\dagger$ to the
right-handed component.  Its $2N_f^2$ real entries are the fields $\phi^r$, $\phi_5^r$; it is a general
complex matrix.  After the fundamental fields are integrated out, Section~\ref{sec:IR}, $\Sigma$ is the
chiral composite field of the low-energy theory.

The matrix $\Sigma$ carries two flavour indices and no generation index.  Its equation of motion, $\Sigma_{ab}=\frac{2g}{N_g}\,\overline{\psi}_L^{\,bA}\psi_R^{aA}$, gives the
interaction~\eqref{eq:fierz} in chiral form,
\begin{equation}
\mathcal L_{4f}=-\frac{2g}{N_g}\,\bigl(\overline{\psi}_L^{\,bA}\psi_R^{aA}\bigr)\bigl(\overline{\psi}_R^{\,aB}\psi_L^{bB}\bigr)\,.
\label{eq:4f-chiral}
\end{equation}

\section{Global Symmetries and Anomalies}
\label{sec:symm}

\label{sec:classical-symm}

At $m_f=0$, and before the $U(1)$ is gauged, the Lagrangian~\eqref{eq:L-lin} is invariant under
\begin{equation}
z^i\to U^i{}_j\,z^j,\qquad
\psi_L^{aA}\to L^a{}_b\,G^A{}_B\,\psi_L^{bB},\qquad
\psi_R^{aA}\to R^a{}_b\,G^A{}_B\,\psi_R^{bB},\qquad
\Sigma\to R\,\Sigma\,L^\dagger,
\label{eq:transf}
\end{equation}
with $U\in U(N)_z$, $L\in U(N_f)_L$, $R\in U(N_f)_R$ and $G\in U(N_g)_V$.  The scalar terms depend on $z$ only
through $U(N)_z$-invariant combinations, and each chirality has its own kinetic term.  In the chiral
form~\eqref{eq:Udef} the Yukawa couplings contract the generation index of $\overline{\psi}_R$ with that of
$\psi_L$, so that both chiralities rotate with the same $G$ and the generation symmetry is vector-like; the
flavour indices are contracted with $\Sigma$, whose transformation in~\eqref{eq:transf} leaves
$\Tr\Sigma^\dagger\Sigma$ invariant, as the four-fermion form~\eqref{eq:4f-chiral} makes manifest.  The $U(1)$
factor of $U(N_g)_V$ coincides with fermion number, $L=R=e^{i\gamma}\mathbf 1$, so that only $SU(N_g)_V$ is
independent.

The covariant derivatives~\eqref{eq:Dlin} gauge the combination $z\to e^{i\omega}z$, $\psi\to e^{-i\omega}\psi$,
of charge $Q_z-Q_V$, where $Q_z$ generates the $U(1)$ of $U(N)_z$ and $Q_V$ is fermion number.  The orthogonal
combination remains global and, modulo gauge transformations, is fermion number $U(1)_V$: the fermion
 bilinears are neutral under it, and the gauge-invariant composites $z^i\psi$ are charged.  Of $U(N)_z$ there
remains $SU(N)$, whose centre acts on $z$ as a gauge transformation combined with fermion number; on the
bosonic gauge invariants, such as $\bar z^iz^j$, the symmetry is therefore $PSU(N)=SU(N)/\mathbb Z_N$.
Altogether, the classical internal symmetry acting faithfully on gauge-invariant operators at $m_f=0$ is
\begin{equation}
G_{\rm cl}=\frac{SU(N)\times U(N_f)_L\times U(N_f)_R\times SU(N_g)_V}{\mathbb Z_N\times\mathbb Z_{N_g}}\,,
\label{eq:Gcl}
\end{equation}
the quotient being generated by $(U,L,R,G)=(\zeta_N\mathbf 1,\zeta_N^{-1}\mathbf 1,\zeta_N^{-1}\mathbf 1,\mathbf 1)$,
with $\zeta_N=e^{2\pi i/N}$, which acts as the gauge transformation of~\eqref{eq:Dlin} with $\omega=2\pi/N$, and by
$(\mathbf 1,\zeta_{N_g}^{-1}\mathbf 1,\zeta_{N_g}^{-1}\mathbf 1,\zeta_{N_g}\mathbf 1)$, with $\zeta_{N_g}=e^{2\pi i/N_g}$, which
leaves every field invariant.
The vector and axial rotations, $U(1)_V$: $L=R=e^{i\beta}$, and $U(1)_A$: $L^\dagger=R=e^{i\beta}$, split the Lie
algebra as $su(N_f)_L\oplus su(N_f)_R\oplus u(1)_V\oplus u(1)_A$.
The mass $m_f$ breaks $U(N_f)_L\times U(N_f)_R$ explicitly to $U(N_f)_V$, $L=R$, and is a spurion with the
transformation of $\Sigma$.  The charges are listed in Table~\ref{tab:symm-cont}; $U(1)_A$ shifts
$\theta\to\theta+2N_gN_f\beta$, as shown below; the discrete transformations $P$, $C$ and $CP$ are
discussed below and listed in Table~\ref{tab:symm-disc}.

\begin{table}[htb]
\centering
\begin{tabular}{lccccccc}
\toprule
 & gauged $U(1)$ & $SU(N)$ & $U(1)_V$ & $U(1)_A$ & $SU(N_f)_L$ & $SU(N_f)_R$ & $SU(N_g)_V$\\
\midrule
$\psi_L$ & $-1$ & $1$ & $1$ & $-1$ & $N_f$ & $1$ & $N_g$\\
$\psi_R$ & $-1$ & $1$ & $1$ & $1$ & $1$ & $N_f$ & $N_g$\\
$z$ & $+1$ & $N$ & $0$ & $0$ & $1$ & $1$ & $1$\\
$\Sigma$ & $0$ & $1$ & $0$ & $2$ & $\bar N_f$ & $N_f$ & $1$\\
\bottomrule
\end{tabular}
\caption{Charges of the fields under the gauged $U(1)$, Eq.~\eqref{eq:Dlin}, and the global symmetries at $m_f=0$, Eq.~\eqref{eq:transf}.}
\label{tab:symm-cont}
\end{table}

Besides the internal symmetries above, the classical theory is scale invariant, since the couplings $f$ and $g$ are
dimensionless.  Neither this invariance nor $U(1)_A$ survives quantisation.  Scale invariance is broken by the trace anomaly: the
theory is asymptotically free and generates an infrared scale, the $CP^{N-1}$ analogue of
$\Lambda_{\rm QCD}$~\cite{DAdda:1978vbw,Witten:1978bc}.  The $U(1)_A$ factor is broken by the axial anomaly, discussed below.  What the remaining symmetries, and the 't~Hooft anomalies of the
non-abelian ones, imply for the infrared is discussed below and in Section~\ref{sec:IR}.

\label{sec:axial}

{Even at $m_f=0$ the axial $U(1)_A$ current is
anomalous,}
\begin{equation}
\partial_\mu\!\left(i\bar\psi\,\gamma^\mu \gamma_5\,\psi\right) = 2N_fN_g\, Q\,,
\label{eq:anomaly}
\end{equation}
{with $Q$ the topological charge density; this is what drives the anomalous
term in the fermionic effective action of Section~\ref{sec:fermion}.  The
Euclidean equations of motion admit instantons of integer charge, suppressed at
large $N$; the $\theta$-dependence of the vacuum energy and the susceptibility is computed in
Sections~\ref{sec:theta-bos}, \ref{sec:theta-light-sec} and~\ref{sec:theta-pi},
and the first non-Gaussian cumulant in Section~\ref{sec:topo}.}
The axial anomaly breaks the classical $U(1)_A$ symmetry down to $\mathbb Z_{2N_gN_f}$.  However, the subgroup
$\mathbb Z_{2N_f}$ generated by the axial rotation $\beta=\pi/N_f$ can be obtained by combining a centre transformation of
$SU(N_f)_R$ with a vector $U(1)_V$ rotation, and is therefore already contained in the continuous symmetry group.
The independent discrete axial symmetry is consequently $\mathbb Z_{2N_gN_f}/\mathbb Z_{2N_f}=\mathbb Z_{N_g}$; it relates the $N_g$
branches of Section~\ref{sec:theta-light-sec}.  The physical significance of this result is apparent from the
transformation of $\det\Sigma$.  While invariant under the continuous non-abelian chiral symmetry and fermion
number, it transforms under the generator of the residual axial symmetry as
$\det\Sigma\to e^{2\pi i/N_g}\det\Sigma$, and thus provides a natural order parameter for the spontaneous breaking of
$\mathbb Z_{N_g}$.  Such a breaking of a discrete symmetry is not forbidden by Coleman's theorem~\cite{Coleman:1973ci}, which allows
$\langle\Sigma\rangle=0$ with $\langle\det\Sigma\rangle\neq0$.  For $N_g=1$, as in four-dimensional QCD, the residual axial group
$\mathbb Z_{2N_f}$ is entirely contained in the connected continuous symmetry group, and there is no independent
discrete axial symmetry.  The distinctive feature of the model for $N_g>1$ is the possibility of spontaneous
breaking of the discrete axial symmetry without spontaneous breaking of the continuous chiral symmetry.

\label{sec:matching-anomaly}

The non-abelian flavour symmetry $SU(N_f)_L\times SU(N_f)_R$ has a 't~Hooft anomaly, which constrains
the infrared theory.  The $N_gN_f$ fermions of~\eqref{eq:L-lin} are $N_g$ copies of an
$N_f$-flavour multiplet, and their left- and right-handed flavour currents, summed over generations,
satisfy the current algebra $J^a(z)J^b(w)\sim N_g\,\delta^{ab}/(z-w)^2+\dots$, with $\Tr(t^at^b)=\delta^{ab}$: each chirality carries
an $SU(N_f)$ affine algebra at level $N_g$, and the level is the anomaly coefficient of
$SU(N_f)_L\times SU(N_f)_R$.  This coefficient is the same at all scales~\cite{tHooft:1979rat}, since the
interactions of~\eqref{eq:L-lin} preserve the flavour symmetry: the gauge field couples to the
flavour-singlet current, and the four-fermion interaction is built from generation-group currents,
which commute with flavour.  The infrared theory must therefore reproduce the two $SU(N_f)$ current
algebras at level $N_g$.  Since in two dimensions a continuous symmetry cannot break
spontaneously~\cite{Coleman:1973ci}, the anomaly is not matched by Goldstone bosons but by
massless excitations that carry the current algebras, the minimal choice being the $SU(N_f)_{N_g}$ Wess--Zumino--Witten
model~\cite{Witten:1983ar,Knizhnik:1984nr}, see also Ref.~\cite{Delmastro:2021otj}; that no other sector stays gapless is a dynamical statement, shown below.

The remaining degrees of freedom are identified by noting that the $N_gN_f$ free fermions realise $U(N_gN_f)_1$, which contains
$SU(N_f)_{N_g}\times SU(N_g)_{N_f}\times U(1)$ as a conformal embedding~\cite{Affleck:1985wa}: the central charges add up,
\begin{equation}
N_gN_f=\frac{N_g(N_f^2-1)}{N_g+N_f}+\frac{N_f(N_g^2-1)}{N_g+N_f}+1\,.
\label{eq:c-count}
\end{equation}
The embedding involves identifications of the common centres of the three factors, so the Hilbert space is not
the unrestricted product of the three.  Only the first factor is protected by the anomaly.  The other two are not, and the dynamics gaps
them: the generation factor $SU(N_g)_{N_f}$ through the four-fermion interaction,
Section~\ref{sec:fixedpoint}, and the $U(1)$ factor, the singlet phase $\alpha$, through the axial
anomaly, Section~\ref{sec:etap}.  The two abelian symmetries above
act on this $U(1)$ factor, $U(1)_A$ shifting $\alpha$ and the fermion number $U(1)_V$ its dual.  Section~\ref{sec:IR} derives the $SU(N_f)_{N_g}$ theory, with its
level and its kinetic coefficient, from the fermion determinant.

\label{sec:CPT}

The topological density $Q=F/2\pi$ of~\eqref{eq:Fdef} changes sign under parity,
$x_1\to-x_1$, and under charge conjugation, $A_\mu\to-A_\mu$, and is even under their
product: in two dimensions the $\theta$-term is odd under P and under C and even under CP.
On the fields of~\eqref{eq:L-lin}, P exchanges the two chiralities, $\psi_L\leftrightarrow\psi_R$,
and leaves $z$ invariant; C conjugates, $\psi\to\psi^c\,\equiv\gamma^0\bar\psi^{\,T}$,  $\bar\psi\to-\psi^T\gamma^0$, so that, in Minkowski signature, $\psi^c=-\psi^*$, and $z\to z^*$, which by~\eqref{eq:Dlin}
reverses $A_\mu$; and the matrix $\Sigma$ of Eq.~\eqref{eq:Udef}, which couples as a mass term,
transforms as
\begin{equation}
{\rm P}:\ \Sigma\to\Sigma^\dagger\,,\qquad
{\rm C}:\ \Sigma\to\Sigma^{*}\,,\qquad
{\rm CP}:\ \Sigma\to\Sigma^{T}\,,
\label{eq:CPT}
\end{equation}
with $x_1\to-x_1$ for P and CP, and the same assignment for the spurion $m_f$; the complete
table is Table~\ref{tab:symm-disc}.

\begin{table}[htb]
\centering
\begin{tabular}{lccc}
\toprule
 & P & C & CP\\
\midrule
$\psi_L$ & $\psi_R$ & $\psi_L^{\,c}$ & $\psi_R^{\,c}$\\
$\psi_R$ & $\psi_L$ & $\psi_R^{\,c}$ & $\psi_L^{\,c}$\\
$z$ & $z$ & $z^*$ & $z^*$\\
$(A_0,A_1)$ & $(A_0,-A_1)$ & $(-A_0,-A_1)$ & $(-A_0,A_1)$\\
$\Sigma$ & $\Sigma^\dagger$ & $\Sigma^*$ & $\Sigma^T$\\
$Q$ & $-Q$ & $-Q$ & $Q$\\
\bottomrule
\end{tabular}
\caption{P, C and CP.  P and CP also send $x_1\to-x_1$; $\psi^c$ denotes the charge conjugate.}
\label{tab:symm-disc}
\end{table}
  The transformation that
sends $\theta\to-\theta$ is therefore C, or equivalently P; both are symmetries of the model at
$\theta=0$ and at $\theta=\pi$, and CP is a symmetry at every $\theta$.  Throughout the paper we
call this transformation C.
In four dimensions $F\tilde F$ is C-even and P-odd, and the symmetry that $\theta$ breaks is CP: the
strong-CP problem and the $U(1)$--CP tension of QCD are in the model statements about C, hence the name
$U(1)$--$\theta$ tension.

\section{Low-Energy Effective Action}
\label{sec:IR}
\label{sec:integrating}\label{sec:lagrangian}\label{sec:final}\label{sec:total}
\label{sec:cba}\label{sec:boson}\label{sec:fermion}\label{sec:polar}\label{sec:cba-final}\label{sec:Falpha}

This section constructs the low-energy effective action of the model, from which the
rest of the paper follows.

 {Performing the Gaussian integrals over the $N$ complex $z^i$ and the
$N_g\times N_f$ fermions leaves an effective action for the composite fields
alone,}
\begin{align}
S_{\rm eff}
&= N\operatorname{Tr}\log\Delta_B
  - N_g\operatorname{Tr}\log\Delta_F
  + \int d^2x\!\left[-\frac{B\,{N}}{2f}
  + \frac{1}{2g}\!\left(\phi^r\phi^r+\phi_5^r\phi_5^r\right)\right],
\label{eq:Seff}
\end{align}
with fluctuation operators
\begin{align}
\Delta_B &= -D_\mu D_\mu+B\,,
\nonumber\\
\Delta_F &= \gamma_\mu D_\mu-m_f
           -\frac{1}{\sqrt{N_g}}\,\lambda^r(\phi^r+\gamma_5\phi_5^r)\,.
\label{eq:operators}
\end{align}
In terms of the matrix $\Sigma$ of Eq.~\eqref{eq:Udef}, which is now the chiral composite field of
the effective action, and at $m_f=0$ (the mass is restored in Section~\ref{sec:massterm}), the Dirac
operator is
\begin{equation}
\Delta_F = \gamma^\mu D_\mu
-\frac{1+i\gamma_5}{2}\,\Sigma
-\frac{1-i\gamma_5}{2}\,\Sigma^\dagger\,,\qquad
D_\mu = \partial_\mu + \frac{iA_\mu}{\sqrt{N}}\,,
\label{eq:DeltaF-chiral}
\end{equation}
by the identity of Eq.~\eqref{eq:Udef}.

{The matrix $\Sigma$ of~\eqref{eq:Udef} is not unitary, and its modulus and
orientation are separated by the polar decomposition}
\begin{equation}
\Sigma=\rho\,e^{i\alpha}\,g_f\,,\qquad
\rho=\rho^\dagger\ge0\,,\qquad
g_f\in SU(N_f)\,,\qquad
e^{i\alpha}g_f\in U(N_f)\,,
\label{eq:polar}
\end{equation}
{with $\alpha$ the flavour-singlet phase.  The orientation is the unitary matrix}
\begin{equation}
\mathcal U\equiv e^{i\alpha}g_f\in U(N_f)\,,\qquad \Sigma=\rho\,\mathcal U\,,
\label{eq:Udef-unitary}
\end{equation}
{which carries the singlet phase and the $SU(N_f)$ orientation; the modulus $\rho$ is fixed by the
constant-background part of the action below, and $\mathcal U$ by its derivative terms, discussed below.}

The polar components inherit the transformations of $\Sigma$, Section~\ref{sec:classical-symm}
and Eq.~\eqref{eq:CPT}: under $U(1)_A$, $\alpha\to\alpha+2\beta$ with $\rho$ and $g_f$ invariant;
under P, C and CP, $\alpha$ and $\mathrm{Im}\Tr g_f$ are odd under P and under C and even under CP, and
the saddle $\rho=M\mathbf 1$ is invariant.  The transformation that sends $\theta\to-\theta$, $\alpha\to-\alpha$ and
$\Tr g_f\to(\Tr g_f)^*$ is the C of Section~\ref{sec:CPT}.

 {The signs are those of $S_{\rm eff}=-\log Z$, i.e.\ $Z=\int e^{-S_{\rm eff}}$: the commuting $z$ give
$(\det\Delta_B)^{-N}$, hence $+N\Tr\log\Delta_B$, and the anti-commuting $\psi$ give
$(\det\Delta_F)^{+N_g}$, hence $-N_g\Tr\log\Delta_F$; with these signs the kinetic terms that the two
determinants induce are positive.}
The determinants are evaluated in the \emph{quasi-constant-field approximation}: the zeroth order of
the derivative expansion, in which they are computed exactly for constant backgrounds $B$, $\Sigma$ and
$F$, without expanding in their magnitudes, and the result is used for backgrounds that vary slowly on
the scale $1/m$, with $m$ the confining scale of the $z$ quanta, defined below; the
two-derivative terms of the orientation $\mathcal U$ are added below, where the neglected corrections
are also stated.

{Integrating out the fundamental fields in the quasi-constant-field approximation, with $F=2\pi Q$ and
the $\theta$-term of~\eqref{eq:Ztheta}, and adding the terms of the fermion determinant with two
derivatives of $\mathcal U$, which vanish on constant backgrounds, gives the effective action of the
model at $m_f=0$.  In the polar variables of~\eqref{eq:Udef-unitary}, $\Sigma=\rho\,\mathcal U$,
every trace of a function of $\Sigma^\dagger\Sigma=\mathcal U^\dagger\rho^2\mathcal U$ depends on the modulus
alone, and $\Tr(\log\Sigma-\log\Sigma^\dagger)=\log\det\Sigma-\log\det\Sigma^\dagger=2iN_f\alpha$.
The modulus is set to its vacuum value $\rho=M\mathbf 1$ in the derivative terms, and the constraint
multiplier $B$ is measured from its stationary value $m^2$ at $\theta=0$; at $\theta\neq0$ it depends on $\theta$ through the saddle value of $Q$.  The result is
\begin{align}
S_{\rm eff}
&= -\frac{N}{4\pi}\int d^2x\,(m^2+B)
  \!\left[\log\frac{m^2+B}{m^2}-\log\frac{m^2+B}{4\pi|Q|}
    +\frac{4\pi|Q|}{m^2+B}\log\frac{\Gamma\!\left(\frac{m^2+B}{4\pi|Q|}+\tfrac{1}{2}\right)}{\sqrt{2\pi}}
  \right]
\nonumber\\
&\quad+\frac{N_g}{4\pi}\int d^2x\;\Tr\bigg\{
  \rho^2\!\left(\log\frac{\rho^2}{M^2}-1\right)
\nonumber\\
&\hspace{4.4em}+4\pi|Q|\!\left[\log\Gamma\!\left(\frac{\rho^2}{4\pi|Q|}\right)
  -\frac{1}{2}\!\left(\frac{\rho^2}{2\pi|Q|}-1\right)
  \log\frac{\rho^2}{4\pi|Q|}
  +\frac{\rho^2}{4\pi|Q|}\, {-\,\tfrac{1}{2}\log(2\pi)}\right]\bigg\}
\nonumber\\
&\quad+i\!\int d^2x\,\bigl(\theta-N_gN_f\,\alpha\bigr)\,Q
+\frac{N_gN_f}{8\pi}\int d^2x\,(\partial_\mu\alpha)^2
\nonumber\\
&\quad+\frac{N_g}{8\pi}\int d^2x\,\Tr\bigl(\partial_\mu g_f^\dagger\partial_\mu g_f\bigr)
+N_g\,\Gamma_{\rm WZ}[g_f]\,,
\label{eq:Stot}
\end{align}
\makeatletter\begingroup\protected@edef\@currentlabel{\getrefnumber{eq:Stot}}%
\label{eq:Veff-resum}\label{eq:anomaly-term}\label{eq:thetaeff}\label{eq:kin-loop}\label{eq:Falpha}%
\label{eq:SFU}\label{eq:det-is-wzw}\label{eq:level}\label{eq:U-split}\label{eq:largez}%
\label{eq:beta}\label{eq:fixedpoint}\label{eq:on-the-point}\endgroup\makeatother
The bosonic and the fermionic parts induce two infrared, RG-invariant scales, the mass $m$ of the
$z$ quanta and the constituent mass $M$ of the fermions, given by
\begin{equation}
m^2 = \mu^2\,e^{-2\pi/f(\mu)}\,,\qquad
M^2 = \mu^2\,e^{-2\pi/g(\mu)}\,,
\label{eq:ren-bos}
\end{equation}
\makeatletter\begingroup\protected@edef\@currentlabel{\getrefnumber{eq:ren-bos}}\label{eq:ren-ferm}\endgroup\makeatother
where $f(\mu)$ and $g(\mu)$ are the couplings $f$ and $g$ of~\eqref{eq:L-lin} at the renormalisation
scale $\mu$.  These equations follow from cancelling the ultraviolet divergences with the gap equation and the
renormalised couplings; for the fermions,
\begin{equation}
\frac{1}{g(\Lambda)}=\frac{1}{2\pi}\log\frac{\Lambda^2}{M^2}\,,\qquad
\frac{1}{g(\mu)}=\frac{1}{g(\Lambda)}-\frac{1}{2\pi}\log\frac{\Lambda^2}{\mu^2}\,.
\label{gap+ren}
\end{equation}
They hold at leading order in the large-$N$ and large-$N_g$ expansions, respectively, and we use them also at
finite $N$ and $N_g$.

Equation~\eqref{eq:Stot} is the starting point of the rest of the paper.  The first line is the
two-dimensional Euler--Heisenberg action of the charged $z$ quanta in the constant field $F$, the bosonic
determinant, obtained by the Schwinger proper-time method~\cite{Heisenberg:1936nmg,Schwinger:1951nm}
and, for the $CP^{N-1}$ model, in~\cite{DAdda:1978vbw}.  The second and third lines arise from the
fermionic determinant following the same heat-kernel method~\cite{Schwinger:1951nm,Riva:1980wq}; we refer to the first three lines together with the
$\theta$-term as the constant-background action, and the modulus $\rho$ enters only there.  The term
$-iN_gN_f\int d^2x\,\alpha Q$ is the Fujikawa
Jacobian~\cite{Fujikawa:1979ay,Fujikawa:1980eg} of the chiral rotation; $\theta$ therefore
enters only as $\theta_{\rm eff}=\theta-N_gN_f\alpha$, the integrated form of the
anomaly~\eqref{eq:anomaly}.  The kinetic terms, with coefficients $N_gN_f/8\pi$ on the singlet phase
and $N_g/8\pi$ on the orientation $g_f$, are the two-derivative terms of the
fermion loop~\cite{DAdda:1978dle}.
Finally, $N_g\Gamma_{\rm WZ}[g_f]$, with $\Gamma_{\rm WZ}[g_f]=-\frac{i}{12\pi}\int_{\mathcal B_3}\Tr\bigl(g_f^{-1}dg_f\bigr)^3$ and $\mathcal B_3$ a three-dimensional ball whose boundary is space-time, is the Wess--Zumino--Witten term at level
$N_g$~\cite{Wess:1971yu,DAdda:1982wwc,Polyakov:1983tt,Witten:1983ar,DiVecchia:1984df,DiVecchia:1984ksr,Naon:1984zp},
discussed below.

We have neglected the derivative corrections to the constant-background fields, of relative
order $\partial^2/M^2$ and $\partial^2/m^2$.  The composite fields $(B,Q,\rho)$ are then eliminated at
their saddle, a stationary-phase evaluation of an exponent $\propto N$ (and $N_g$).

For a weak topological background, $z=(m^2+B)/(4\pi|Q|)\gg1$, the Stirling expansion of
$\log\Gamma(z+\tfrac12)$ in the first line of~\eqref{eq:Stot} yields a leading term that is an induced
kinetic term for the gauge field, with $B=0$, its value at $\theta=0$; at $\theta\neq0$, $B$ depends on $\theta$, but this first contributes at order $Q^4$,
\begin{equation}
S_{\rm eff}^{\rm bos}\big|_{\rm leading}
= \frac{N}{24\pi}\int d^2x\;\frac{F^2}{m^2} + \mathcal{O}(F^4)\,.
\label{eq:photon-kinetic}
\end{equation}
{The auxiliary gauge field thus \emph{acquires} its kinetic term from the
quantum fluctuations of the $z^i$: this is the dynamically generated photon of
the $CP^{N-1}$ model~\cite{DAdda:1978vbw,Haber:1980uy}, here with its
coefficient fixed by the determinant.  Its very existence is tied to the
dynamically generated scale $m$: were the theory scale invariant, no Maxwell
term (and hence no $\theta$-dependence) would emerge~\cite{Rabinovici:2011jj}.  The Stirling tail of the fermionic
$\Gamma$-function piece, at large $z_F\equiv\rho^2/(4\pi|Q|)$, adds}
\begin{equation}
S_{\rm eff}^{\rm ferm}\Big|_{\rm leading}
\;\supset\;
\frac{N_g}{12\pi}\int d^2x\;F^2\,\Tr\!\bigl[\rho^{-2}\bigr]
\;+\;\mathcal O(F^4)\,.
\label{eq:photon-kinetic-ferm}
\end{equation}
{and at $\rho=M\mathbf 1$, with $\Tr[\rho^{-2}]=N_f/M^2$, the total photon kinetic
term is}
\begin{equation}
S_{\rm eff}\Big|_{\rm photon\ kinetic,\,vac}
\;=\;\int d^2x\,\frac{F^2}{24\pi}
\left[\frac{N}{m^2} \;+\; \frac{2\,N_g\,N_f}{M^2}\right]\,.
\label{eq:photon-kinetic-tot}
\end{equation}
{The fermionic piece is suppressed by $2N_g N_f m^2/(N M^2)$ relative to the
bosonic one and matters at finite $N$, in line with the $1/N$ counting.}

\label{sec:fixedpoint}
\label{sec:chiral-realisation}
\label{sec:wz}
\label{sec:fourfermi}\label{sec:ff-generation}\label{sec:ff-abelian}\label{sec:ff-one}

The constant-background action of~\eqref{eq:Stot} gives the $SU(N_f)$ orientation $g_f$ no
potential, every term in it being a function of $\rho$ alone.  Read as a statement about the vacuum this
would mean a spontaneously broken $SU(N_f)_L\times SU(N_f)_R$ with $N_f^2-1$ Goldstone bosons, which Coleman's theorem
forbids~\cite{Coleman:1973ci}.  The dynamics of $g_f$ is given by the last two terms of~\eqref{eq:Stot},
the $SU(N_f)$ Wess--Zumino--Witten model~\cite{Wess:1971yu,Witten:1983ar}.  The coefficient of the
Wess--Zumino term is the integer $N_g$: it is the level
$k=N_g$, the same number as the level of the current algebra of Section~\ref{sec:matching-anomaly}.  The
kinetic coefficient obtained from the determinant, $N_g/8\pi$, is precisely the value at which the
model is conformal~\cite{Witten:1983ar,Knizhnik:1984nr}.  The low-energy theory of the orientation is
therefore an interacting conformal field theory, with central charge $N_g(N_f^2-1)/(N_g+N_f)$, the first
term of~\eqref{eq:c-count}.  This is the essential difference from four dimensions, where the chiral
Lagrangian of the pions is an expansion in derivative interactions suppressed by powers of $1/f_\pi^2$,
all irrelevant, and flows in the infrared to the non-interacting fixed point of free Goldstone
bosons~\cite{Weinberg:1978kz,Gasser:1983yg}.

{In the infrared CFT the chiral symmetry $SU(N_f)_L\times SU(N_f)_R$ is
realised by holomorphic and antiholomorphic currents, the generation-summed fermion bilinears, which
generate two commuting affine algebras at level $k=N_g$~\cite{Witten:1983ar,Knizhnik:1984nr}; an affine
primary in the representation $R$ of $SU(N_f)$ has conformal weight $h_R=C_2(R)/[2(k+N_f)]$, with
$C_2({\rm F})=(N_f^2-1)/N_f$ for $\Tr(t^at^b)=\delta^{ab}$.  The chiral order parameter $g_f$ transforms as $(\bar N_f,N_f)$, $g_f\to Rg_fL^\dagger$, and has
scaling dimension $\Delta=2h_{\rm F}$,}
\begin{equation}
\Delta=2h_{\rm F}=\frac{N_f^2-1}{N_f(N_g+N_f)}\,,
\qquad
\Delta\big|_{N_g=1}=\frac{N_f-1}{N_f}\,,\qquad
\Delta\big|_{N_f=2}=\frac{3}{2(N_g+2)}\,,
\label{eq:Delta}
\end{equation}
as in two-dimensional QCD with $N_g$ colours~\cite{Gepner:1984au}, {so $0<\Delta<1$, $g_f$ is relevant, and its correlator decays as $|x|^{-2\Delta}$ for
$|x|\gg1/M$.  Under the conformal embedding~\eqref{eq:c-count} the chiral fermion bilinear, which
carries a flavour and a generation index pair, factorises into one primary of each factor,
$\bar\psi_R^{\,aA}\psi_L^{bB}\sim (g_f^\dagger)^{ba}\,(h_g^\dagger)^{BA}\,e^{-i\alpha}$, the conjugate of the transformation of $\Sigma$: the flavour
orientation $g_f\in SU(N_f)$, the generation primary $h_g\in SU(N_g)$, the fundamental primary of
$SU(N_g)_{N_f}$ and the orientation of the generation sector, and the singlet vertex $e^{-i\alpha}$, of axial charge $-2$.  The
generation primary has $\Delta[h_g]=(N_g^2-1)/N_g(N_f+N_g)$ and the singlet vertex $e^{i\alpha}$ has $1/(N_gN_f)$, so that
$\Delta[g_f]+\Delta[h_g]+1/(N_gN_f)=1$, the dimension of the free bilinear.  Since the bilinears of the
action are generation singlets, $h_g$ enters only through $\Tr h_g$, invariant under $U(N_g)_V$; for
$g>0$ it takes a vacuum value in the gapped generation sector, which breaks no continuous symmetry.}  The product form reproduces the dimension and the transformation properties of the bilinear, but not its correlation functions~\cite{Frishman:1987cx}; with $\Tr h_g$ frozen to its vacuum value the light action is not affected, as in the strong-coupling limit of two-dimensional QCD~\cite{Date:1986xe,Frishman:1987cx}.

{This is the two-dimensional realisation of chiral symmetry.  The radial mode condenses,
$\langle\rho\rangle=M\mathbf 1$, and this breaks nothing, a multiple of the identity being inert under
$\rho\to R\rho R^\dagger$; the orientation fluctuates as a conformal field, $\langle\mathcal U\rangle=0$
by Coleman's theorem~\cite{Coleman:1973ci,Mermin:1966fe}, so
$\langle\bar\psi P_+\psi\rangle\propto M\langle\Tr\,\mathcal U^\dagger\rangle=0$: there is no chiral condensate, no
Goldstone boson, and the chiral order parameter shows quasi-long-range order with the
exponent~\eqref{eq:Delta}.  The constituent mass $M$ nevertheless separates the radial excitations of $\rho$, whose
threshold is $2M$ at the leading saddle, from the light sector, which contains no isolated pole: the
non-singlet channel is a continuum starting at zero, with spectral density $\propto s^{\Delta-1}$, and so is
the singlet scalar bilinear, represented below $m_{\eta'}$ by $\langle e^{i\alpha}\rangle\,\mathrm{Re}\Tr g_f$; the $\eta'$ is
the pole at $m_{\eta'}$ of the singlet axial current and of $Q$, while at $m_f=0$, where $\langle\Tr g_f\rangle=0$, the
singlet pseudoscalar bilinear two-point function has no isolated pole, since it creates the $\eta'$ only together with flavour states, Appendix~\ref{app:pole}.  This is the ``almost spontaneously broken''
mode of two-dimensional large-$N$ theories~\cite{Witten:1978qu,Ferrando:1992dg}, made exact by the
identification of the infrared theory.

By~\eqref{eq:fierz} the four-fermion term is the product of the left- and right-handed $SU(N_g)$ generation
currents plus a Thirring term of the singlet current, both with coupling proportional to $g$.  The
first runs, at leading order in $1/N_g$, as $\mu\,dg/d\mu=-g^2/\pi$.  For $g>0$ the interaction is attractive
in the scalar channel and grows in the infrared, $g(\mu)=\pi/\log(\mu/M)$, that follows from \eqref{gap+ren}, with $M$ the scale
of~\eqref{eq:ren-bos}: the scale is generated by dimensional transmutation, as in the Gross--Neveu model~\cite{Gross:1974jv}.
The generation sector $SU(N_g)_{N_f}$ is gapped, as the colour sector is in the generalised Gross--Neveu
model~\cite{Affleck:1985wa}; the same light theory arises in two-dimensional QCD with gauge group $U(N_g)$ and $N_f$
flavours~\cite{Delmastro:2021otj}, and $\Tr h_g$ freezes to its vacuum value.  The second is exactly
marginal; its coefficient, the coupling at the cutoff, vanishes in the continuum limit for $N_g>1$, and a
nonzero value would only rescale the singlet kinetic term of~\eqref{eq:Stot}.  The interaction
being a flavour singlet, the level $N_g$, the dimension $\Delta$ and the anomaly coefficient $N_gN_f$ do not
depend on $g$.  Below $m_{\eta'}$ the fermion mass term $m_f\bar\psi\psi$ is then represented by $\Tr g_f$, of
dimension $\Delta$.  

At $N_g=1$ there is
no generation group: the interaction is the exactly marginal abelian Thirring term alone, no scale $M$ is generated, and we choose its coefficient to vanish.

\section{The $\eta'$ Mass}
\label{sec:etap}
\label{sec:etap-mass}\label{sec:WV-sec}\label{sec:WV}\label{sec:photon}

We now derive the first consequence of the effective action~\eqref{eq:Stot}: the mass of the
flavour-singlet pseudoscalar at $\theta=0$.  The anomalous term ties the singlet phase $\alpha$ to the
topological charge density with the coefficient $N_gN_f$, and the bosonic sector supplies the energy
cost of a nonzero topological charge.  Together they give the singlet a mass at leading order in
$1/N$, the two-dimensional form of the Witten--Veneziano relation.  The dependence on $\theta$ is the
subject of Section~\ref{sec:topo}.

For a weak topological background, with $B$ and $\rho$ at their stationary values, the
constant-background lines of~\eqref{eq:Stot} reduce to the induced kinetic term~\eqref{eq:photon-kinetic}
of the gauge field, which with $F=2\pi Q$ is $\pi N Q^2/6m^2$, and the singlet sector of~\eqref{eq:Stot}
becomes
\begin{equation}
S_{\rm singlet}=\int d^2x\,\Bigl[\frac{Q^2}{2\chi_t^{\rm bos}}
+i\,\bigl(\theta-N_gN_f\,\alpha\bigr)\,Q
+\frac{N_gN_f}{8\pi}\,(\partial_\mu\alpha)^2\Bigr]\,,
\qquad
\chi_t^{\rm bos}=\frac{3m^2}{\pi N}\,,
\label{eq:Stot-weak}
\end{equation}
where $\chi_t^{\rm bos}$ is the leading large-$N$ topological susceptibility of the bosonic
model~\cite{DAdda:1978vbw,Witten:1978bc}.  The remaining terms of~\eqref{eq:Stot}, the $SU(N_f)$
Wess--Zumino--Witten action of $g_f$ at level $N_g$, do not involve $Q$, $\theta$ or $\alpha$: at $m_f=0$ the
orientation decouples from the singlet sector, and a fermion mass couples them,
Sections~\ref{sec:mass}--\ref{sec:largeN}.  In this section $\theta=0$.

In~\eqref{eq:Stot-weak} $Q$ appears without derivatives, and at $\theta=0$ integrating it out at its saddle
$Q_\star=iN_gN_f\chi_t^{\rm bos}\alpha$ gives the potential
$V(\alpha)=\tfrac12(N_gN_f)^2\chi_t^{\rm bos}\alpha^2$.  In terms of the canonically normalised singlet
field $\eta'=\sqrt{N_gN_f/4\pi}\;\alpha$, $V=\tfrac12m_{\eta'}^2\eta'^2$, with
\begin{equation}
m_{\eta'}^2=4\pi N_gN_f\,\chi_t^{\rm bos}
=\frac{12\,N_gN_f\,m^2}{N}\,.
\label{eq:WV-mass}
\end{equation}
{At $N_g=N_f=1$ it reduces to the result of~\cite{Witten:1978bc}.  The coefficient $N_gN_f$ is the anomaly
coefficient of~\eqref{eq:anomaly}.}  Throughout the paper $m_{\eta'}$ denotes this anomalous mass, which is the
physical mass of the singlet at $m_f=0$, to the order considered here.
\makeatletter\begingroup\protected@edef\@currentlabel{\getrefnumber{eq:WV-mass}}\label{eq:Falpha-g}\label{eq:meta-g}\endgroup\makeatother
With the fermion loop included in the induced kinetic term, Eq.~\eqref{eq:photon-kinetic-tot}, the coefficient of
$Q^2/2$ in~\eqref{eq:Stot-weak} becomes $1/\chi_t^{\rm bos+ferm}$, with
\begin{equation}
\frac{1}{\chi_t^{\rm bos+ferm}}=\frac{1}{\chi_t^{\rm bos}}+\frac{2\pi N_gN_f}{3M^2}\,,\quad
m_{\eta'}^2\to4\pi N_gN_f\,\chi_t^{\rm bos+ferm}=\frac{12\,N_gN_f}{N/m^2+2N_gN_f/M^2}\,,
\label{eq:meta-ferm}
\end{equation}
the susceptibility of the $z$ and fermion loops with the singlet phase held fixed, which reduces to
$\chi_t^{\rm bos}$ at leading order in $1/N$.

\label{sec:etap-order}
Equation~\eqref{eq:meta-ferm} keeps the fermion loop in the induced Maxwell term, within the derivative
expansion of Section~\ref{sec:IR}; a complete next-order pole mass would also need the momentum dependence of
the gauge and singlet two-point functions.  Two scales enter~\eqref{eq:meta-ferm}: the mass $m$ of the $z$ quanta, which sets the induced photon
coupling and hence $\chi_t^{\rm bos}$, and the constituent mass $M$ of the fermions, through the fermion loop.
The fermion-loop term is of relative order $2N_gN_f\,m^2/(NM^2)$, so at leading order in $1/N$ the $\eta'$
mass is~\eqref{eq:WV-mass}, set by $m$ alone and independent of the fermion mass $m_f$; the coefficient
$N_gN_f$, being the anomaly coefficient, is one-loop exact.  Since $m_{\eta'}^2/M^2=12N_gN_f\,m^2/(NM^2)\ll1$ for $N_gN_f\,m^2\ll NM^2$, the $\eta'$ is
light compared with the constituent mass.  Beyond $m_{\eta'}^{-1}$ the singlet is frozen and the remaining
light degrees of freedom are those of the orientation $g_f$.

{Define the flavour-singlet axial current with $T^0=\lambda^0/\sqrt2=\,\mathbf 1_{N_f}/\sqrt{2N_f}$,
summed over generations,}
\begin{equation}
J^{0}_{5\mu}=\frac{1}{\sqrt{2N_f}}\,i\bar\psi\gamma_\mu\gamma_5\psi\,,\qquad
\partial_\mu J^{0}_{5\mu}=\sqrt{2N_f}\,N_g\,Q\,,\qquad
\langle0|J^{0}_{5\mu}|\eta'(p)\rangle=iF_{\eta'}p_\mu\,,
\label{eq:J50}
\end{equation}
{the divergence being~\eqref{eq:anomaly} and the last relation written in
Minkowski signature.  The unnormalised current generates the rotation
$\alpha\to\alpha+2\beta$, so from the kinetic term of $\alpha$ it is, in Minkowski signature,
$(N_gN_f/2\pi)\,\partial_\mu\alpha=\sqrt{N_gN_f/\pi}\;\partial_\mu\eta'$, whence}
\begin{equation}
F_{\eta'}=\frac{1}{\sqrt{2N_f}}\,\sqrt{\frac{N_gN_f}{\pi}}\,,\qquad
F_{\eta'}^2=\frac{N_g}{2\pi}\,,
\label{eq:Fetap}
\end{equation}
{and~\eqref{eq:WV-mass} takes the Witten--Veneziano form}
\begin{equation}
m_{\eta'}^2=\frac{\bigl(\sqrt{2N_f}\,N_g\bigr)^2\chi_t^{\rm bos}}{F_{\eta'}^2}
=\frac{2N_f\,N_g^2\,\chi_t^{\rm bos}}{F_{\eta'}^2}\,,
\label{eq:WV-form}
\end{equation}
which with $F_{\eta'}^2=N_g/2\pi$ is~\eqref{eq:WV-mass}.
{At $N_g=1$ this is $m_{\eta'}^2=2N_f\chi_t^{\rm bos}/F_{\eta'}^2$ with
$F_{\eta'}^2=1/2\pi$, the form of the four-dimensional
relation~\cite{Witten:1979vv,Veneziano:1979ec} with $N_f$ flavours; for
$N_g>1$ the current is summed over generations, the anomaly coefficient
carries $N_g$, and $F_{\eta'}^2$ grows with $N_g$ like $f_\pi^2$ with $N_c$.
The normalisation of $T^0$ drops out, since $T^0\to sT^0$ rescales
$F_{\eta'}$ and the anomaly coefficient by the same $s$.}

In terms of the field strength~\eqref{eq:Stot-weak} at $\theta=0$ is
\begin{equation}
\mathcal L=\frac{F^2}{2e^2}-\frac{i}{2\pi}\,N_gN_f\,\alpha\,F
+\frac{N_gN_f}{8\pi}\,(\partial_\mu\alpha)^2\,,\qquad e^2=\frac{12\pi m^2}{N}\,.
\label{eq:photon-alpha}
\end{equation}
A two-dimensional gauge field has no propagating degree of freedom, and the coupled system has one massive
mode.  Inverting the quadratic form of~\eqref{eq:photon-alpha}, with $F=2\pi Q$, gives the two-point functions
\begin{equation}
\begin{gathered}
\langle Q\,Q\rangle(p)=\frac{\chi_t^{\rm bos}\,p^2}{p^2+m_{\eta'}^2}\,,\qquad
\langle\alpha\,\alpha\rangle(p)=\frac{4\pi}{N_gN_f}\,\frac{1}{p^2+m_{\eta'}^2}\,,\qquad
\langle Q\,\alpha\rangle(p)=\frac{i\,m_{\eta'}^2/N_gN_f}{p^2+m_{\eta'}^2}\,,
\end{gathered}
\label{eq:2pt}
\end{equation}
with a single pole at $m_{\eta'}^2=e^2N_gN_f/\pi$, Eq.~\eqref{eq:WV-mass}.  The residues factorise: $F$ and $\eta'$
interpolate the same state, and the residue of $\langle\alpha\,\alpha\rangle$ gives $F_{\eta'}$, Eq.~\eqref{eq:Fetap}.  The mass is
the Schwinger mass of a photon coupled to $N_gN_f$ charged species~\cite{Schwinger:1962tp}: the $\eta'$ is the pole of the
correlator of $Q$, as in QCD, and, in the language of the Schwinger model, the screened induced photon.

\section{The $\theta$ Dependence}
\label{sec:topo}
\label{sec:screening}
\label{sec:theta-bos}
\label{sec:theta-eff}
\label{sec:theta-chiral}
\label{sec:QQ}
\label{sec:spectral}

We now restore $\theta$, at $m_f=0$; its dependence with a fermion mass is the subject of Section~\ref{sec:tension}.  Without fermions the singlet phase is absent, and for a constant topological
background the partition function~\eqref{eq:Ztheta}, after the $z$ quanta are integrated out and the
multiplier $B$ is set at its saddle, becomes
\begin{equation}
Z(\theta)=\int\mathcal DQ\;\exp\Bigl\{-\int d^2x\,\Bigl[\mathcal L^{\rm bos}_{\rm eff}(Q)+i\theta Q\Bigr]\Bigr\}\,,
\qquad
\mathcal L^{\rm bos}_{\rm eff}(Q)=\frac{Q^2}{2\chi_t^{\rm bos}}-\frac{\pi^3N}{10}\,\frac{Q^4}{m^6}+\mathcal O(Q^6)\,.
\label{eq:Ztheta-bos}
\end{equation}
The quadratic term is that of~\eqref{eq:Stot-weak}.  The $\theta$-term is imaginary in Euclidean signature, so the saddle lies on the imaginary axis,
$Q_\star=-iq_\star$, and the vacuum energy density $E^{\rm bos}_{\rm vac}(\theta)=-V^{-1}\log Z(\theta)$,
with $V$ the volume, is the value of the exponent at the saddle.  At quadratic order, completing the
square,
\begin{equation}
\begin{gathered}
\frac{Q^2}{2\chi_t^{\rm bos}}+i\theta Q=\frac{\bigl(Q+i\chi_t^{\rm bos}\theta\bigr)^2}{2\chi_t^{\rm bos}}
+\frac12\,\chi_t^{\rm bos}\theta^2\,,
\qquad
q_\star=\chi_t^{\rm bos}\,\theta\,,
\\
E^{\rm bos}_{\rm vac}(\theta)-E^{\rm bos}_{\rm vac}(0)=\frac12\,\chi_t^{\rm bos}\,\theta^2\,.
\end{gathered}
\label{eq:Ebos-quad}
\end{equation}
With the quartic term the saddle moves to $\theta=q_\star/\chi_t^{\rm bos}+(2\pi^3N/5m^6)\,q_\star^3$, and
\begin{equation}
E^{\rm bos}_{\rm vac}(\theta)-E^{\rm bos}_{\rm vac}(0)=\frac12\,\chi_t^{\rm bos}\,\theta^2
\Bigl[1-\frac{27}{5}\,\frac{\theta^2}{N^2}+\mathcal O\bigl(\theta^4/N^4\bigr)\Bigr]\,,
\qquad |\theta|\le\pi\,.
\label{eq:Ebos}
\end{equation}
\makeatletter\begingroup\protected@edef\@currentlabel{\getrefnumber{eq:Ebos}}\label{eq:LF-bos}\endgroup\makeatother
Since $q_\star\sim m^2\theta/N$, each further power of $Q^2$ costs $(\theta/N)^2$, and the vacuum
energy is $Nm^2$ times a function of $\theta/N$.  At fixed $\theta$ the quadratic term is therefore the
leading order in $1/N$, and the higher powers of $Q$ give the non-Gaussian cumulants of the topological
charge; the coefficient $-27/5N^2$ agrees with the large-$N$
literature~\cite{Campostrini:1991kv,Vicari:2008jw,Rossi:2016uce,Bonanno:2018xtd}.  Equation~\eqref{eq:Ebos}
is the energy of the constant background electric field $F_\star=2\pi Q_\star$ of the two-dimensional
$\theta$-vacuum~\cite{Coleman:1976uz,DAdda:1978vbw,Witten:1978bc}; outside $|\theta|\le\pi$ it is continued
periodically, $\theta\to\theta+2\pi k$ with the integer $k$ that minimises it.  At $\theta=\pi$ the
branches $k=0$ and $k=-1$ are degenerate and C is spontaneously broken, in line with the mixed anomaly, or
the global inconsistency, between C and the $PSU(N)$ symmetry of the $z^i$ at $\theta=\pi$, and established at
large $N$~\cite{Komargodski:2017dmc}.

With fermions $\theta$ enters~\eqref{eq:Stot-weak} only through
$\theta_{\rm eff}=\theta-N_gN_f\alpha$, Section~\ref{sec:IR}.  The same completion of the square
gives the potential of the singlet phase,
\begin{equation}
V(\alpha)=\frac12\,\chi_t^{\rm bos}\,\bigl(\theta-N_gN_f\,\alpha\bigr)^2\,,
\label{eq:LQ}
\end{equation}
\makeatletter\begingroup\protected@edef\@currentlabel{\getrefnumber{eq:LQ}}\label{eq:thetaeff-etap}\endgroup\makeatother
whose curvature does not depend on $\theta$: $\theta$ shifts the minimum, and the mass~\eqref{eq:WV-mass}
is the same at every $\theta$.

At $m_f=0$ nothing else depends on $\alpha$, which relaxes to $\theta_{\rm eff}=0$ (mod $2\pi$), and
$\theta$ is screened~\cite{DAdda:1978dle,Witten:1979vv,Veneziano:1979ec},
\begin{equation}
E_{\rm vac}(\theta)=\text{const}\,,\qquad
\chi_t=\frac{\partial^2E_{\rm vac}}{\partial\theta^2}=0\,.
\label{eq:chiral-screening}
\end{equation}
This is exact, since it uses only the anomaly coefficient $N_gN_f$ in $\theta_{\rm eff}$.  The
screening and the $\eta'$ mass are the same phenomenon: by Eq.~\eqref{eq:2pt},
\begin{equation}
\langle Q\,Q\rangle(p)=\frac{\chi_t^{\rm bos}\,p^2}{p^2+m_{\eta'}^2}
=\chi_t^{\rm bos}-\frac{\chi_t^{\rm bos}\,m_{\eta'}^2}{p^2+m_{\eta'}^2}\,,
\label{eq:QQ}
\end{equation}
a contact term $\chi_t^{\rm bos}$ cancelled at $p=0$ by the $\eta'$ pole.  In general, writing
$\langle Q\,Q\rangle(p)=A-\int ds\,\sigma(s)/(p^2+s)$ with contact term $A$ and spectral function
$\sigma(s)=\sum_n|\langle0|Q|n\rangle|^2\delta(s-m_n^2)+\sigma_{\rm cont}(s)$, the vanishing of
$\chi_t$ is the sum rule
\begin{equation}
A=\sum_n\frac{|\langle0|Q|n\rangle|^2}{m_n^2}+\int\!ds\,\frac{\sigma_{\rm cont}(s)}{s}\,.
\label{eq:WV-spectral}
\end{equation}
\makeatletter\begingroup\protected@edef\@currentlabel{\getrefnumber{eq:WV-spectral}}\label{eq:spectral}\endgroup\makeatother
Here $A=\chi_t^{\rm bos}$ and the $\eta'$ alone saturates the sum, giving~\eqref{eq:WV-mass}.
Beyond constant fields the $z\bar z$ continuum above $s=4m^2$ contributes at the same order in
$1/N$, and $A$ and the integral are separately cutoff dependent; a finite definition is
$A^{-1}=\partial_Q^2\Gamma_{\rm inv}|_{Q=0}$, with $\Gamma_{\rm inv}$ the $U(1)_A$-invariant part of the 1PI
effective action of $Q$ and of the fermion bilinears, at fixed singlet phase~\cite{DiVecchia:2026mrz}.

\section{The Mass Term in the Infrared CFT}
\label{sec:mass}
\label{sec:massterm}
\label{sec:thetabar}
\label{sec:evenodd}
\label{sec:intout}
\label{sec:scales}
\label{sec:light-deformation}
\label{sec:real-split}
\label{sec:exchange}

For $m_f\neq0$ the mass term $m_f\bar\psi\psi$ has the form of the Yukawa coupling of Eq.~\eqref{eq:Udef} at $\Sigma=m_f$.  After the shift $\Sigma\to\Sigma-m_f$ of the auxiliary field, which is proportional to the unit matrix and therefore changes only its flavour-singlet scalar component, $\Tr(\Sigma+\Sigma^\dagger)$, the fermion determinant is the same function of $\Sigma$ as at $m_f=0$, and the
mass enters only through the tree-level term of the auxiliary fields, which adds to~\eqref{eq:Stot},
up to a constant,
\begin{equation}
S_m=-\frac{N_g\,m_f}{2g}\int d^2x\,\Tr\bigl(\Sigma+\Sigma^\dagger\bigr)\,.
\label{eq:mass-linear}
\end{equation}
\makeatletter\begingroup\protected@edef\@currentlabel{\getrefnumber{eq:mass-linear}}\label{eq:Sigma-mf}\label{eq:gap-mf}\endgroup\makeatother
The factor $N_g$ comes from the normalisation of $\Sigma$, Eq.~\eqref{eq:Udef}.  For a complex mass matrix the term is $\Tr(m_f^\dagger\Sigma+\Sigma^\dagger m_f)$.  The full action is
then invariant under $\Sigma\to e^{2i\beta}\Sigma$, $m_f\to e^{2i\beta}m_f$,
$\theta\to\theta+2N_gN_f\beta$, and the physical angle is
\begin{equation}
\bar\theta=\theta-N_g\arg\det m_f\,.
\label{eq:thetabar}
\end{equation}
We take $m_f$ real and positive, and $\theta$ stands for $\bar\theta$.  On $\Sigma=M\,\mathcal U$,
$\mathcal U=e^{i\alpha}g_f$, the mass term is
\begin{equation}
S_m=-\frac{N_g\,m_fM}{2g}\int d^2x\,\Tr\bigl(\mathcal U+\mathcal U^\dagger\bigr)\,,
\label{eq:mass-U}
\end{equation}
\makeatletter\begingroup\protected@edef\@currentlabel{\getrefnumber{eq:mass-U}}\label{eq:mass-alpha}\label{eq:mass-evenodd}\endgroup\makeatother
Eq.~\eqref{eq:mass-U} holds for any $N_g>1$, with $g$ renormalised by the gap equation, Eq.~\eqref{gap+ren}.  Since $1/g$ diverges in the ultraviolet, \eqref{eq:mass-U} is finite only if the bare mass vanishes in the ultraviolet in such a way that $m_f/g$ is finite.  By~\eqref{gap+ren} this requires
\begin{equation}
m_f(\Lambda)=\frac{m_f(\mu)}{1+\frac{g(\mu)}{2\pi}\log\frac{\Lambda^2}{\mu^2}}\,,
\label{massren}
\end{equation}
so that $m_f(\mu)/g(\mu)$ is RG invariant, as is the product $m_f\bar\psi\psi$ of the fundamental theory: the fermion mass runs as the coupling, $m_f(\mu)\propto1/\log(\mu/M)$, as in the Gross--Neveu model~\cite{Gross:1974jv}. 

At leading order in $1/N_g$ the field $\Sigma$ requires no multiplicative renormalisation, since the ultraviolet divergence of the fermion determinant is absorbed into $g$, and by the equation of motion of $\Sigma$ the bilinear $\bar\psi\psi$ is represented by $\frac{N_g}{2g}\Tr(\Sigma+\Sigma^\dagger)$, up to a constant from the shift of $\Sigma$, that is by $\frac{N_gM}{g}\,\mathrm{Re}\Tr\,\mathcal U$, where $M$ is the vacuum value of the radial mode.  By the gap equation, Eq.~\eqref{gap+ren}, which involves only $\Sigma^\dagger\Sigma$, this coefficient is $\frac{N_gM}{2\pi}\log(\Lambda^2/M^2)$ at the cutoff: the factor $1/g$ carries the logarithm of the fermion loop.  For $N_g\to\infty$ the fluctuations of $g_f$ are suppressed by $1/\sqrt{N_g}$, the Wess--Zumino term disappears, only the kinetic term survives, and the orientation can be set to $g_f=\mathbf 1$, as if chiral symmetry were spontaneously broken: this is the evasion of Coleman's theorem at infinite $N_g$~\cite{Witten:1978qu}.

At finite $N_g$ the full Wess--Zumino--Witten action, kinetic and topological terms, is present, chiral symmetry is unbroken, $\langle g_f\rangle=0$, and instead of Goldstone bosons there is a conformal theory, in terms of whose fields the fermion bilinear must be written below $M$.

Below the constituent mass $M$ two fields remain: the flavour orientation $g_f$, described by the
$SU(N_f)_{N_g}$ conformal field theory, and the singlet phase $\alpha$, of mass $m_{\eta'}$.  The fermion
mass term is added by writing the fermion bilinear in terms of these fields.  By the factorisation of
Section~\ref{sec:fixedpoint}, with $\Tr h_g$ frozen to its vacuum value in the gapped generation sector,
\begin{equation}
\sum_{A=1}^{N_g}\bar\psi^{\,aA}P_+\psi^{bA}\;\longrightarrow\;
\frac{N_g}{2g}\,M\,e^{-i\alpha}\,(g_f^\dagger)^{ba}\,,
\label{eq:matching}
\end{equation}
where $a,b$ are flavour indices, the transposition follows from $\Sigma\to R\Sigma L^\dagger$ in~\eqref{eq:Udef}, and $g_f$ and $e^{i\alpha}$ are the dimensionless unitary fields of $\Sigma=M\,e^{i\alpha}g_f$, normalised at the scale $M$.  Both sides have mass dimension one, and at leading order in $1/N_g$ the coefficient $N_g/2g$ follows from~\eqref{eq:mass-U}.
Equation~\eqref{eq:matching} matches the fermionic theory onto the theory below $M$: $\Sigma$ is a generation singlet, the
generation sector is gapped, and its primary is replaced by its vacuum value, proportional to $M^{\Delta[h_g]}$.
The operators below $M$ are $M^{1/N_gN_f}e^{i\alpha}$ and $M^{\Delta}\Tr g_f$, of dimensions $1/N_gN_f$ and
$\Delta$, since $\langle e^{i\alpha}(x)e^{-i\alpha}(0)\rangle=(M|x|)^{-2/N_gN_f}$ for $1/M\ll|x|\ll1/m_{\eta'}$ and
$\langle\Tr g_f(x)\Tr g_f^\dagger(0)\rangle\propto(M|x|)^{-2\Delta}$ for $|x|\gg1/M$.  Since
$\Delta[h_g]+1/N_gN_f+\Delta=1$, the right-hand side of~\eqref{eq:matching} is
\begin{equation}
\frac{N_g}{2g}\,M^{\Delta[h_g]}\,\bigl(M^{1/N_gN_f}e^{-i\alpha}\bigr)\bigl(M^{\Delta}(g_f^\dagger)^{ba}\bigr)\,,\nonumber
\end{equation}
an operator of scaling dimension $1/N_gN_f+\Delta=1-\Delta[h_g]$ times the constant $M^{\Delta[h_g]}$, which carries the
remaining mass dimension.  With its conjugate, the mass term~\eqref{eq:mass-linear} becomes
$-\frac{N_gm_fM}{2g}\bigl[e^{-i\alpha}\Tr g_f^\dagger+e^{i\alpha}\Tr g_f\bigr]$.  It therefore couples the orientation to the singlet
phase $\alpha$, and with the singlet sector of Sections~\ref{sec:etap} and~\ref{sec:topo} the Lagrangian below
$M$ is
\begin{equation}
\mathcal L=\mathcal L_{SU(N_f)_{N_g}}+\frac{N_gN_f}{8\pi}\,(\partial_\mu\alpha)^2
+\frac12\,\chi_t^{\rm bos}\bigl(\theta-N_gN_f\,\alpha\bigr)^2
-\frac{N_gm_fM}{g}\,\mathrm{Re}\bigl[e^{i\alpha}\,\Tr g_f\bigr]\,.
\label{eq:eta-L}
\end{equation}
Every term has dimension two.  For $M_{\pi}\ll m_{\eta'}$ the singlet fluctuations about a constant $\alpha$ are
integrated out: the vertex is replaced by its expectation value in the massive singlet vacuum,
$(m_{\eta'}/M)^{1/N_gN_f}e^{i\alpha}$, and the coupling of the operator $M^{\Delta}\Tr g_f$ of dimension $\Delta$ is
\begin{equation}
w_m=\frac{N_gm_fM}{g}\Bigl(\frac{m_{\eta'}}{M}\Bigr)^{1/N_gN_f}M^{-\Delta}=\frac{N_gm_f}{g}\,M^{\Delta[h_g]}\,m_{\eta'}^{1/N_gN_f}\,,
\label{eq:wm}
\end{equation}
positive and of dimension $2-\Delta$; the fluctuations themselves are the exchange of the $\eta'$.\footnote{\label{fn:split}For $M_\pi\gg m_{\eta'}$ the phase $\alpha$ belongs to the light theory, the deforming operator is the product $(M^{1/N_gN_f}e^{i\alpha})(M^{\Delta}\Tr g_f)$, of dimension $\Delta+1/N_gN_f$, with the coupling $\frac{N_gm_f}{g}M^{\Delta[h_g]}$ of dimension $1+\Delta[h_g]$, and $M_\pi\propto(m_fM^{\Delta[h_g]}/g)^{1/(1+\Delta[h_g])}$, Section~\ref{sec:cross-order}.  In both regimes $M_\pi$ depends on $m_f$ only through the RG-invariant ratio $m_f/g$.}  For a constant singlet phase the light action is
\begin{equation}
S_{\rm light}=S_{SU(N_f)_{N_g}}
-\frac{w_mM^{\Delta}}{2}\int d^2x\,\Bigl[e^{-i\alpha}\Tr g_f^\dagger+e^{i\alpha}\Tr g_f\Bigr]\,,
\label{eq:deformation-theta}
\end{equation}
and its value of $\alpha$ is fixed, together with the vacuum, in Section~\ref{sec:theta-light-sec}.  At
$\theta=0$ the vacuum has $\alpha=0$, and
\begin{equation}
S_{\rm light}=S_{SU(N_f)_{N_g}}
-\frac{w_mM^{\Delta}}{2}\int d^2x\,\Bigl[\Tr g_f^\dagger+\Tr g_f\Bigr]\,,
\label{eq:deformation}
\end{equation}
whose classical energy is lowest at $g_f=\mathbf 1$.  In real operators,
\begin{equation}
-\frac{w_mM^{\Delta}}{2}\bigl[e^{-i\alpha}\Tr g_f^\dagger+e^{i\alpha}\Tr g_f\bigr]
=-w_mM^{\Delta}\bigl[\cos\alpha\,\mathrm{Re}\Tr g_f-\sin\alpha\,\mathrm{Im}\Tr g_f\bigr]\,,
\label{eq:real-split}
\end{equation}
with $\mathrm{Re}\Tr g_f$ even and $\mathrm{Im}\Tr g_f$ odd under C, $g_f\to g_f^*$.  For $N_f=2$
the trace of an $SU(2)$ matrix is real, and the leading mass deformation contains no C-odd flavour operator.  For $N_f\geq3$, $M^{\Delta}\mathrm{Im}\Tr g_f$
is a relevant C-odd flavour singlet of dimension $\Delta$ with coefficient $w_m\sin\alpha$, nonzero when
$\theta\neq0$.  By $SU(N_f)_V$ and C, under which $\mathrm{Im}\Tr g_f$ is odd, its three-meson matrix elements are of the $d^{abc}$ type, so for equal masses those with
three pions vanish at all momenta; for $N_f=3$ the first non-vanishing ones involve the $\eta_8$ or a kaon
pair.  The exchange of the $\eta'$ is needed only where the first order in $w_m$ is not enough: at
$\theta=\pi$ for $N_f=2$, $N_g=1$, where $\alpha=\pm\pi/2$ and the first-order coupling vanishes, and for
unequal masses.

\section{The Mass-Deformed $SU(N_f)_{N_g}$ Theory and Hyperscaling}
\label{sec:hyper}
\label{sec:deformation}
\label{sec:phase}

Hyperscaling~\cite{Widom:1965pus,Kadanoff:1966wm,Josephson:1967,Fisher:1974uq} is the statement that in a conformal theory deformed by a single relevant coupling every quantity scales with that coupling as fixed by its dimension.  Here the coupling is $w_m$, of mass dimension $2-\Delta$, so that every mass is proportional to $w_m^{1/(2-\Delta)}$~\cite{Zamolodchikov:1995xk}.  We call $M_{\pi}$ the mass gap opened by $m_f$ in the light action~\eqref{eq:deformation}, the mass of the lightest state of the
light sector.  We call it the pion mass by analogy with QCD and with the two-flavour Schwinger model, where
it is the mass of the isotriplet; the light states are not Goldstone bosons.  The conformal theory has no
scale of its own, so $M_{\pi}$ is the only one, and every dimensionful quantity of the light sector is a pure
number times the power of $M_{\pi}$ fixed by its dimension.  At $m_f=0$ there is no deformation and the light sector
stays conformal.  Hyperscaling holds at leading order in the separation of scales, with
corrections governed by the dimensions of the operators induced by the heavy sectors.

The scale $M_{\pi}$ follows from the flow of the mass term from $M$ to the infrared.  At $M$ its coefficient
in~\eqref{eq:eta-L} is $N_gm_fM/g$.  Between $M$ and $m_{\eta'}$ the orientation and the singlet both fluctuate, the
operator $e^{i\alpha}\Tr g_f$ has dimension $\Delta+1/N_gN_f$, and the fluctuations between $M$ and the energy $E$
reduce the coefficient to $\frac{N_gm_fM}{g}(E/M)^{\Delta+1/N_gN_f}$.  Below $m_{\eta'}$ the singlet is frozen, only
the orientation fluctuates, and the coefficient is
$\frac{N_gm_fM}{g}(m_{\eta'}/M)^{1/N_gN_f}(E/M)^{\Delta}=w_mE^{\Delta}$, with $w_m$
of~\eqref{eq:wm}.  The flow stops where the gap opens,\footnote{We exclude the possibility that the massive theory flows to another
conformal theory in the infrared.  The massive flow is established at $N_g=1$, $N_f=2$, where the flow is solvable,
and at large $N_g$, where the orientation is classical.}\ at $E\sim M_{\pi}$, a scale fixed by the Ward identity
of the non-singlet axial current at zero momentum,
$F_\pi^2M_{\pi}^2\,[1+\mathcal O(1/N_g)]=2m_f\langle\bar\psi\psi\rangle$ per flavour, with $F_\pi^2=N_g/2\pi$ and the
right-hand side evaluated at $E\sim M_{\pi}$.  Hence
\begin{equation}
M_{\pi}^2\sim\frac{N_gm_fM}{g}\Bigl(\frac{m_{\eta'}}{M}\Bigr)^{1/N_gN_f}\Bigl(\frac{M_{\pi}}{M}\Bigr)^{\Delta}\,,\nonumber
\end{equation}
that is $M_{\pi}\propto w_m^{1/(2-\Delta)}$, and
\begin{equation}
\begin{gathered}
M_{\pi}\propto M\,\Bigl(\frac{N_g\,m_f}{g\,M}\Bigr)^{\nu_m}\Bigl(\frac{m_{\eta'}}{M}\Bigr)^{\nu_m/N_gN_f}\,,\qquad
\nu_m=\frac{1}{2-\Delta}\,,\\
2\nu_m=\frac{2N_f(N_g+N_f)}{2N_fN_g+N_f^2+1}
=1+\frac{N_f^2-1}{2N_fN_g}+\mathcal O(N_g^{-2})\,,
\end{gathered}
\label{eq:Mstar}
\end{equation}
\makeatletter\begingroup\protected@edef\@currentlabel{\getrefnumber{eq:Mstar}}\label{eq:crossover}\label{eq:noncommute}\label{eq:div-eta}\label{eq:chi-cross}\endgroup\makeatother
Since $m_f/g$ is RG invariant, so is $M_{\pi}$; at fixed $g$ it is proportional to $m_f^{\nu_m}$, and the powers of $m_f$ below are understood in this sense.  Equation~\eqref{eq:Mstar} holds for $M_{\pi}\ll m_{\eta'}$.
Through $m_{\eta'}$, with $m_{\eta'}^2=12N_gN_fm^2/N$, it depends weakly on $N$, $M_{\pi}\propto N^{-\nu_m/2N_gN_f}$, a
dependence that disappears for the classical orientation, $N_g\to\infty$.  At fixed $m_f$ the limit $N\to\infty$
cannot be taken in~\eqref{eq:Mstar}, since the anomalous mass $m_{\eta'}$ eventually falls below $M_{\pi}$ and the singlet joins the
light theory, Section~\ref{sec:cross-order}.  Since $\nu_m\Delta[h_g]=1-\nu_m-\nu_m/N_gN_f$, $M_{\pi}$ is $M$ times powers of the two small ratios $N_gm_f/gM$ and
$m_{\eta'}/M$, and at fixed $M$ and $m_{\eta'}$ it grows as $m_f^{\nu_m}$, with $\tfrac12<\nu_m<1$.  The two ends
of the interval are the free fermion, $\Delta\to1$, where $M_{\pi}\propto m_f$, and the classical orientation,
$N_g\to\infty$, where $\Delta\to0$, $\Delta[h_g]\to1$ and $M_{\pi}^2\to4\pi m_fM/g$, from the canonically normalised orientation, the two-dimensional analogue
of the Gell-Mann--Oakes--Renner relation.  The flow fixes the exponents of~\eqref{eq:Mstar} at any $N_g$, with no
assumption on the states that saturate the Ward identity; saturation by the lightest states, which gives the
Gell-Mann--Oakes--Renner relation and fixes the constant, holds only at large $N_g$.  In two dimensions $F_\pi$ is
dimensionless and the continuum is suppressed by powers of $1/F_\pi^2\sim1/N_g$ only, while in QCD it is suppressed
by $M_\pi^2/f_\pi^2\sim m_q/(N_c\Lambda_{\rm QCD})$: there the chiral limit justifies pion-pole dominance, here only
the large-$N_g$ limit does.  The constant of proportionality in~\eqref{eq:Mstar} depends on $N_g$ and
$N_f$; for $N_g\to\infty$ its square tends to $4\pi/N_g$.  At $N_f=2$, $N_g=1$, where $\Delta=\tfrac12$ and there is no
generation sector, $M_{\pi}\propto m_f^{2/3}m_{\eta'}^{1/3}$, the light mass of the two-flavour Schwinger
model~\cite{Coleman:1976uz}.

Table~\ref{tab:exponents} lists the exponents for $N_f=2$.  The condensate is the mass operator evaluated at the scale of the gap,
$\langle\bar\psi\psi\rangle\propto M_{\pi}^{\Delta}\propto m_f^{\nu_m\Delta}$, as in the Ward identity above.  Its exponent
$\nu_m\Delta$ vanishes only at
$N_g=\infty$, so the limits do not commute: at every finite $N_g$ the condensate vanishes as $m_f\to0$, while at
$N_g=\infty$ the orientation is classical and, if the radial mode takes its saddle value, the condensate stays at $N_gN_fM/g$.  At large but finite $N_g$
the factor $(m_f/M)^{\nu_m\Delta}(m_{\eta'}/M)^{2\nu_m/N_gN_f}$ stays close to one as long as $\Delta\log(M/m_f)\ll1$, so the
condensate is near its saddle value over a wide range of masses before it vanishes.  As $\Delta\to0$ the exponents
approach those of QCD, while the two fixed points remain different.

\begin{table}[htb]
\centering
\begin{tabular}{ccccc}
\toprule
$N_g$ & $\Delta$ & $\nu_m$ & $2\nu_m$ & $\nu_m\Delta$\\
\midrule
$1$ & $1/2$ & $2/3$ & $4/3$ & $1/3$\\
$2$ & $3/8$ & $8/13$ & $16/13$ & $3/13$\\
$5$ & $3/14$ & $14/25$ & $28/25$ & $3/25$\\
$10$ & $1/8$ & $8/15$ & $16/15$ & $1/15$\\
$\infty$ & $0$ & $1/2$ & $1$ & $0$\\
\bottomrule
\end{tabular}
\caption{Exponents of the mass-deformed $SU(2)_{N_g}$ theory: $M_{\pi}\propto m_f^{\nu_m}$, vacuum energy and
$\chi_t\propto m_f^{2\nu_m}$, condensate $\propto m_f^{\nu_m\Delta}$.  For small $N_g$, outside the window $N_f\ll N_g$,
the entries are predictions of the conformal theory alone.}
\label{tab:exponents}
\end{table}

By hyperscaling the vacuum energy density, of dimension two, is a pure number times the square of the
scale.  The singlet phase enters through the coupling.  For $N_f=2$ the trace of an $SU(2)$ matrix is real,
$\Tr g_f^\dagger=\Tr g_f$, so the deformation~\eqref{eq:deformation-theta} is the single operator
$-\tfrac{w_mM^{\Delta}}{2}\bigl(e^{-i\alpha}+e^{i\alpha}\bigr)\Tr g_f=-w_mM^{\Delta}\cos\alpha\,\Tr g_f$.  Its sign is removed by
the centre element $g_f\to-g_f$, a symmetry of the conformal theory, so the coupling is $w_m|\cos\alpha|$ and,
by~\eqref{eq:Mstar}, the scale is $M_{\pi}(\alpha)=M_{\pi}|\cos\alpha|^{\nu_m}$.  Hence
\begin{equation}
E_{\rm sing}(\alpha)=-a\,M_{\pi}(\alpha)^2=-a\,M_{\pi}^2\,|\cos\alpha|^{2\nu_m}\;\propto\;-\,m_f^{2\nu_m}\,,\qquad a>0\,,
\label{eq:Mstar-gamma}
\end{equation}
\makeatletter\begingroup\protected@edef\@currentlabel{\getrefnumber{eq:Mstar-gamma}}\label{eq:fsing}\label{eq:E1}\label{eq:FH}\endgroup\makeatother
with $M_{\pi}$ the scale at $\alpha=0$.  This is the non-analytic part of the vacuum energy; since
$1<2\nu_m<2$, it dominates the analytic terms of order $m_f^2$ from the heavy sectors.  There is no term
linear in $m_f$: the classical minimum $g_f=\mathbf 1$ would give $-N_fw_mM^{\Delta}\propto-m_f$, but
$\langle\Tr g_f\rangle=0$ in the conformal theory.  This is the difference from four dimensions, where
$\langle\mathcal U\rangle\neq0$ and the linear term is the leading one.  The number $a$ is positive, since by
the variational principle the deformation can only lower the vacuum energy, and at $N_g=1$, $N_f=2$ it is
known exactly~\cite{Zamolodchikov:1995xk}.  The condensate vanishes in the chiral limit as a non-integer
power, $\langle\bar\psi\psi\rangle=-\partial E_{\rm sing}/\partial m_f\propto m_f^{2\nu_m-1}=m_f^{\nu_m\Delta}$; at $N_g=1$ the power is $(N_f-1)/(N_f+1)$, that of the multi-flavour Schwinger model~\cite{Smilga:1995qf,Hetrick:1995yx}.

For $N_f\geq3$ the trace is complex and the phase cannot be absorbed into the coupling; the power of
$m_f$ is the same, and $|\cos\alpha|^{2\nu_m}$ is replaced by a universal function of the flow, even under C,
$\alpha\to-\alpha$, and of period $2\pi/N_f$ by the centre symmetry $\Tr g_f\to e^{2\pi i/N_f}\Tr g_f$.

\section{The $U(1)$--$\theta$ Tension}
\label{sec:theta-light-sec}
\label{sec:theta-light}
\label{sec:theta-limits}
\label{sec:tension}

The singlet phase is fixed by the two terms of~\eqref{eq:eta-L} that depend on it: the anomaly term
$\tfrac12\chi_t^{\rm bos}(\theta-N_gN_f\alpha)^2$, lowest at $\alpha=\theta/N_gN_f$, and the fermion-mass term, the vacuum
energy~\eqref{eq:Mstar-gamma} of the light sector, lowest at $\alpha=0$.  For $M_{\pi}\ll m_{\eta'}$ the vacuum
energy is the minimum over $\alpha$ of
\begin{equation}
E(\alpha;\theta)=E_{\rm sing}(\alpha)+\frac12\,\chi_t^{\rm bos}\,\bigl(\theta-N_gN_f\,\alpha\bigr)^2\,.
\label{eq:Seff-light}
\end{equation}
\makeatletter\begingroup\protected@edef\@currentlabel{\getrefnumber{eq:Seff-light}}\label{eq:Seff-classical}\label{eq:envelope}\endgroup\makeatother
Near $\alpha=0$, since $|\cos\alpha|^{2\nu_m}=1-\nu_m\alpha^2+\mathcal O(\alpha^4)$, the light-sector
energy is $-aM_{\pi}^2+\nu_m aM_{\pi}^2\alpha^2$, and for small $\theta$ the minimum of~\eqref{eq:Seff-light} is at
\begin{equation}
\alpha_\star=\frac{N_gN_f\,\chi_t^{\rm bos}}{2\nu_m aM_{\pi}^2+(N_gN_f)^2\chi_t^{\rm bos}}\;\theta\,,
\label{eq:Codd}
\end{equation}
and the susceptibility $\chi_t=\partial_\theta^2E_{\rm vac}$ is that of the two curvatures in series,
\begin{equation}
\frac{1}{\chi_t}=\frac{1}{\chi_t^{\rm bos}}+\frac{(N_gN_f)^2}{2\nu_m aM_{\pi}^2}\,,
\qquad
\chi_t\simeq\frac{2\nu_m\,a\,M_{\pi}^2}{(N_gN_f)^2}\propto m_f^{2/(2-\Delta)}\,.
\label{eq:tension-model}
\end{equation}
\makeatletter\begingroup\protected@edef\@currentlabel{\getrefnumber{eq:tension-model}}\label{eq:light-cumulants}\label{eq:eta-def}\endgroup\makeatother
The approximate form holds for $\nu_m aM_{\pi}^2\ll(N_gN_f)^2\chi_t^{\rm bos}$, that is $M_{\pi}\ll m_{\eta'}$.  The
susceptibility carries the non-integer power $2/(2-\Delta)$ of the fermion mass, and is suppressed with
respect to a linear dependence by $(m_f/M)^{\nu_m\Delta}(m_{\eta'}/M)^{2\nu_m/N_gN_f}$; the amplitude $a$ cancels from
every ratio $\chi_t(\theta)/\chi_t(0)$.  For $M_{\pi}\ll m_{\eta'}$ the curvature of the bosonic term dominates, the bosonic term pins the singlet phase at
$\alpha=(\theta+2\pi k)/N_gN_f$, the light sector selects the branch $k$, and for $N_f=2$
\begin{equation}
E_{\rm vac}(\theta)=-a\,M_{\pi}^2
\max_{k=0,\dots,N_g-1}\Bigl|\cos\frac{\theta+2\pi k}{N_gN_f}\Bigr|^{2\nu_m}\,.
\label{eq:Evac-light}
\end{equation}
\makeatletter\begingroup\protected@edef\@currentlabel{\getrefnumber{eq:Evac-light}}\label{eq:Evac-chiral}\endgroup\makeatother
The integer $k$ takes $N_g$ values because the energy has period $2\pi/N_f$ in $\alpha$, by the centre
symmetry $g_f\to e^{2\pi i/N_f}g_f$, $\alpha\to\alpha-2\pi/N_f$, which leaves $e^{i\alpha}\Tr g_f$ unchanged: the
shift $k\to k+N_g$ changes $\alpha$ by $2\pi/N_f$.  The appearance of $N_g$ inequivalent singlet-phase sectors is related to the independent discrete axial
symmetry of Section~\ref{sec:symm}.  At $\Sigma=M\,e^{i\alpha}g_f$, with $\det g_f=1$, the minima
$\alpha=(\theta+2\pi k)/N_gN_f$ of the anomalous term correspond to $\det\Sigma=M^{N_f}e^{i(\theta+2\pi k)/N_g}$: there are
$N_g$ inequivalent determinant phases, permuted by $\mathbb Z_{N_g}$.  At $m_f=0$, since $\det g_f=1$,
$\langle\det\Sigma\rangle=M^{N_f}\langle e^{iN_f\alpha}\rangle\neq0$ once the radial mode has its vacuum value and the singlet is
pinned by the anomaly; with the singlet kinetic term $N_gN_f/8\pi$ and $\alpha$ fluctuating between $m_{\eta'}$ and $M$, $|\langle e^{iN_f\alpha}\rangle|=(m_{\eta'}/M)^{N_f/N_g}$: for $g>0$ and at large $N_g$ the $N_g$ sectors are degenerate vacua and $\mathbb Z_{N_g}$ is
spontaneously broken.  At $m_f\neq0$ the mass term breaks $\mathbb Z_{N_g}$ explicitly and selects the
branch of lowest energy in~\eqref{eq:Evac-light}.

The same mechanism, a discrete axial symmetry whose degenerate vacua become branches with a fractional dependence on $\theta$ once a fermion mass is added, is at work in the Schwinger model with fermions of charge larger than one~\cite{Misumi:2019dwq}.  For $N_g=1$ all these
configurations have the same determinant, consistently with the absence of an independent discrete axial
symmetry; this does not preclude additional vacuum branches associated with the flavour dynamics in the
massive theory, nor spontaneous C breaking at $\theta=\pi$.  Thus $N_g$ determines the number of independent
discrete axial sectors, whereas the vacuum branch structure of the massive theory also depends on $N_f$ and on
the flavour dynamics.  For $N_f\geq3$ the profile $|\cos\alpha|^{2\nu_m}$ is
replaced by the universal function of Section~\ref{sec:hyper}, and the maximum runs over the same $N_g$
branches.  For $N_f\geq3$ the same holds for $\chi_t$, with $2\nu_maM_{\pi}^2$ in~\eqref{eq:tension-model} replaced by the
curvature $\partial_\alpha^2E_{\rm sing}$ at $\alpha=0$, also proportional to $M_{\pi}^2$.  This curvature receives two contributions, from $\mathrm{Re}\Tr g_f$ at first
order and from $\mathrm{Im}\Tr g_f$ at second order in~\eqref{eq:real-split}, with the same power of $m_f$.  For $N_g\to\infty$ their sum
takes the classical value $N_gN_f\,m_fM/g$, which does not vanish, and we do not expect a cancellation at finite $N_g$.  At $N_g=1$ the energy~\eqref{eq:Evac-light} is that of the two-flavour Schwinger model~\cite{Coleman:1976uz}; for $N_f$ flavours that model has, in a self-consistent approximation, the profile $[\cos(\theta/N_f)]^{2N_f/(N_f+1)}$ for $|\theta|\le\pi$, with a cusp at $\theta=\pi$ for $N_f\geq3$~\cite{Hetrick:1995yx}.  In the rest of the paper $\alpha$ denotes this vacuum value of the singlet phase.

Equation~\eqref{eq:tension-model} interpolates between the limits of the model.  For heavy fermions,
$\nu_m aM_{\pi}^2\gg(N_gN_f)^2\chi_t^{\rm bos}$, the phase is frozen, $\chi_t\to\chi_t^{\rm bos}$ and nothing screens
$\theta$.  This end is formal: the curvature $2\nu_maM_{\pi}^2$ is derived for $M_{\pi}\ll m_{\eta'}$.  In the chiral limit $\chi_t\to0$, Eq.~\eqref{eq:chiral-screening}.  As $N_g\to\infty$,
$\Delta\to0$ and $2\nu_m aM_{\pi}^2$ becomes $N_gN_f\,m_fM/g$, the curvature of the classical mass term~\eqref{eq:mass-U};
$\chi_t$ is then linear in $m_f$, and this remains a good approximation as long as
$\Delta\log(M/m_f)\ll1$.

In QCD~\cite{DiVecchia:2026mrz} the same computation is done with the 1PI effective action $\Gamma$ of the
quark bilinear $\bar q_Rq_L$ and of the topological charge density $Q$.  The anomalous $U(1)_A$ Ward identity
fixes the dependence of $\Gamma$ on $\theta$ and on the phases of $\bar q_Rq_L$, and minimising over them gives,
as in~\eqref{eq:tension-model}, two curvatures in series,
\begin{equation}
\frac{1}{\chi_{\rm QCD}}=\frac{1}{A}+\sum_i\frac{1}{2|H|\,m_i}\,,
\label{eq:DSSVY27}
\end{equation}
\makeatletter\begingroup\protected@edef\@currentlabel{\getrefnumber{eq:DSSVY27}}\label{eq:Gamma-QCD}\endgroup\makeatother
with $A$ the quenched susceptibility that gives the singlet its anomalous mass, $m_i$ the quark masses
and $|H|$ the modulus of the condensate.  Since $A$ is what solves the $U(1)$ problem, $\chi_{\rm QCD}$,
and with it CP violation at nonzero $\theta$, can vanish only if a quark is massless or $\theta$ is made
dynamical by an axion.  The model realises~\eqref{eq:DSSVY27} at leading order, with $N_f\to N_gN_f$,
$A=\chi_t^{\rm bos}$ and $2|H|m_i\to2\nu_m aM_{\pi}^2/N_gN_f$, and the squared curvature mass of the singlet at zero momentum, not in general its pole mass, is
$m_{\eta'}^2+8\pi\nu_m aM_{\pi}^2/N_gN_f$, the anomalous term plus the one due to the fermion mass.\footnote{Had we also included the fermion loop in the induced kinetic term, as in Eq.~\eqref{eq:meta-ferm}, $A$ would be $\chi_t^{\rm bos+ferm}$, and the anomalous term of the curvature mass would be $4\pi N_gN_f\chi_t^{\rm bos+ferm}$.}
The conclusion therefore holds even though two ingredients of the QCD argument are absent in two
dimensions: there is no condensate, by Coleman's theorem, and no isolated non-singlet pseudoscalars below
the rest of the spectrum: at $m_f=0$ the non-singlet channel is a continuum starting at zero, and at
$m_f\neq0$ all its states have masses of order $M_{\pi}$.  Their roles are taken by the
matching coefficient of~\eqref{eq:matching} and by the scale $M_{\pi}$.  What the realisation of chiral
symmetry decides is only the power of $m_f$ in $\chi_t$.

\subsection{The crossover and the order of limits}
\label{sec:cross-order}

The light sector has two scales: the anomalous mass $m_{\eta'}$ of the singlet, Eq.~\eqref{eq:WV-mass}, which is
its mass at $m_f=0$ and, at $m_f\neq0$, only the anomalous contribution to it,
and the gap $M_{\pi}$ opened by the fermion mass.  By~\eqref{eq:Mstar} they are equal at the crossover mass
\begin{equation}
\frac{N_g\,m_f^\times}{g\,M}\sim\Bigl(\frac{m_{\eta'}}{M}\Bigr)^{1+\Delta[h_g]}
\sim\Bigl(\frac{N_gN_f}{N}\Bigr)^{(1+\Delta[h_g])/2}\Bigl(\frac{m}{M}\Bigr)^{1+\Delta[h_g]}\,,
\label{eq:xcross}
\end{equation}
since $1-\Delta-1/N_gN_f=\Delta[h_g]$.

For $m_f\ll m_f^\times$ the singlet decouples before the deformation becomes strong.  The light flow is the
$SU(N_f)_{N_g}$ theory deformed by $\Tr g_f$, of dimension $\Delta$, and the results above hold:
$M_{\pi}/m_{\eta'}\propto(m_f/m_f^\times)^{\nu_m}$, $\chi_t$ is given by~\eqref{eq:tension-model}, and the squared curvature mass of the singlet receives the correction
$8\pi\nu_maM_{\pi}^2/N_gN_f$ to its anomalous value.

For $m_f\gg m_f^\times$ the deformation becomes strong before the singlet decouples.  The flow is then the
$SU(N_f)_{N_g}$ theory together with the compact boson $\alpha$ of kinetic term $\frac{N_gN_f}{8\pi}(\partial_\mu\alpha)^2$,
deformed by $e^{i\alpha}\Tr g_f$, of dimension $\Delta+1/N_gN_f=1-\Delta[h_g]$, with the coupling
$\frac{N_gm_f}{g}M^{\Delta[h_g]}$, of dimension $1+\Delta[h_g]$, footnote~\ref{fn:split}.  Under the same assumption of a massive flow with a single scale,
$M_{\pi}\propto(m_fM^{\Delta[h_g]}/g)^{1/(1+\Delta[h_g])}$, the exponent of two-dimensional QCD with gauge group $SU(N_g)$, where
the singlet is not gapped~\cite{Gepner:1984au,Date:1986xe,Frishman:1987cx}, so $M_{\pi}/m_{\eta'}\propto(m_f/m_f^\times)^{1/(1+\Delta[h_g])}$.  In this regime the anomalous mass $m_{\eta'}$ is parametrically
smaller than $M_{\pi}$, but the physical mass of the singlet is also of order $M_{\pi}$, since the fermion mass gaps the
singlet and the non-singlet sectors alike.  As $N\to\infty$ at fixed $m_f$ the anomaly decouples, and at large
$N_g$, where the mass term is quadratic in the fields, the singlet becomes degenerate with the non-singlet states, as in the nonet of
large-$N_c$ QCD.  This requires $m_{\eta'}\ll M_{\pi}\ll\min(M,m)$, a range that exists for
$m_{\eta'}\ll M$, since $m_{\eta'}^2=12N_gN_fm^2/N\ll m^2$ at large $N$.  The anomaly now enters only through the term $\tfrac12\chi_t^{\rm bos}(\theta-N_gN_f\alpha)^2$
of~\eqref{eq:eta-L}.  To first order in $\chi_t^{\rm bos}$, and since $\langle\alpha\rangle=0$ by C, it gives
$E_{\rm vac}(\theta)-E_{\rm vac}(0)=\tfrac12\chi_t^{\rm bos}\theta^2$ on the branch that contains $\theta=0$, so
$\chi_t=\chi_t^{\rm bos}\bigl[1+\mathcal O(m_{\eta'}^2/M_{\pi}^2)\bigr]$: the heavy-fermion end
of~\eqref{eq:tension-model} is reached for $m_f\gg m_f^\times$.

The two regimes differ in the magnitude of the C-odd vacuum response relative to the scale of the light dynamics.  The ratio
$(\partial E_{\rm vac}/\partial\theta)/M_{\pi}^2$ is, for $m_f\ll m_f^\times$, a function of $\theta$ alone, independent of $m_f$,
since $E_{\rm vac}\propto M_{\pi}^2$ by~\eqref{eq:Evac-light}.  For $m_f\gg m_f^\times$ it is
$\chi_t^{\rm bos}\theta/M_{\pi}^2=(\theta/4\pi N_gN_f)(m_{\eta'}/M_{\pi})^2$, which vanishes as $m_f$ grows.

Since $m_{\eta'}^2\propto e^2=12\pi m^2/N$, the crossover mass vanishes as $N\to\infty$ at fixed $M$: taking
$N\to\infty$ at fixed $m_f$ leads to $m_f\gg m_f^\times$, and taking $m_f\to0$ at fixed $N$ leads to $m_f\ll m_f^\times$.  The
two limits therefore do not commute,
\begin{equation}
\lim_{N\to\infty}\lim_{m_f\to0}\frac{\partial\log M_{\pi}}{\partial\log m_f}=\frac{1}{2-\Delta}\,,\qquad
\lim_{m_f\to0}\lim_{N\to\infty}\frac{\partial\log M_{\pi}}{\partial\log m_f}=\frac{1}{1+\Delta[h_g]}\,,
\label{eq:order-limits}
\end{equation}
and the ratio above tends to a function of $\theta$ in the first order and to zero in the second, although
$\partial E_{\rm vac}/\partial\theta$ itself vanishes in both.  The same happens for $N_g\to\infty$ and $m_f\to0$, for
the condensate, Section~\ref{sec:hyper}: each of the two large parameters, $N$ and $N_g$, fails to commute with
the chiral limit, the first through the crossover, the second through the freezing of the flavour
orientation.

At $N_g=1$ there is no generation sector, $\Delta[h_g]=0$ and $m_f^\times\sim m_{\eta'}$.  For $N_f=2$,
$M_{\pi}\propto m_f^{2/3}m_{\eta'}^{1/3}$ for $m_f\ll m_{\eta'}$ and $M_{\pi}\propto m_f$ for $m_f\gg m_{\eta'}$, where the deformation
is the fermion mass itself.  These are the strong- and weak-coupling regimes of the two-flavour Schwinger
model~\cite{Coleman:1976uz}, whose full interpolation is mapped in Ref.~\cite{Cuomo:2026kmy}.  For $N_g>1$ the
crossover takes place between two interacting conformal theories, and the exponents on both sides depend
on $N_g$.

\subsection{Comparison with QCD}
\label{sec:QCD-comparison}
The comparison with four-dimensional QCD disentangles three phenomena that coexist there: the spontaneous
breaking of continuous chiral symmetry, the anomalous mass of the singlet and the screening of the topological
susceptibility.  In QCD the non-abelian chiral symmetry is spontaneously broken, the chiral condensate is nonzero,
and the $\eta'$ can be viewed, particularly at large $N_c$, as a would-be Goldstone boson that acquires its mass
through the axial anomaly.  In our model, by contrast, at finite $N_g$ continuous chiral symmetry is unbroken and
the condensate vanishes.  At $m_f=0$ the infrared theory is the interacting conformal $SU(N_f)_{N_g}$
Wess--Zumino--Witten model, while the low-energy theory also contains the massive singlet $\eta'$, whose mass is
generated by the Schwinger mechanism of the induced photon.  The two are compatible: the $\eta'$ decouples from
the infrared fixed point at energies well below its mass.

Despite the different realisations of chiral symmetry, both theories satisfy a Witten--Veneziano relation.  In
QCD, in the chiral limit and at leading order in $1/N_c$~\cite{Witten:1979vv,Veneziano:1979ec},
\begin{equation}
m_{\eta'}^2f_\pi^2=2N_f\,\chi_{\rm YM}\,,
\end{equation}
with $\chi_{\rm YM}$ the topological susceptibility of pure Yang--Mills theory.  In our
model the corresponding relation, Eq.~\eqref{eq:WV-form} of Section~\ref{sec:etap}, reads
\begin{equation}
m_{\eta'}^2F_{\eta'}^2=2N_f\,N_g^2\,\chi_t^{\rm bos}\,,\qquad F_{\eta'}^2=\frac{N_g}{2\pi}\,,
\end{equation}
with $F_{\eta'}$ defined by the matrix element of the singlet axial current $J^0_{5\mu}$, Eq.~\eqref{eq:Fetap}, so that
$m_{\eta'}^2=4\pi N_gN_f\,\chi_t^{\rm bos}=12N_gN_f\,m^2/N$, Eq.~\eqref{eq:WV-mass}, with $m$ the mass of the $z$
quanta.  The additional factor $N_g^2$ reflects the anomaly coefficient $\sqrt{2N_f}\,N_g$ of $J^0_{5\mu}$,
Eq.~\eqref{eq:J50}.  Whereas in QCD the number of colours controls both the topological expansion and the decay
constant, here these roles are played by the two independent parameters $N$ and $N_g$.  More importantly, the decay
constant is nonzero although continuous chiral symmetry is unbroken: it measures the coupling of the massive singlet
to the axial current, not a spontaneous breaking.  The Witten--Veneziano mechanism therefore requires neither a
would-be Goldstone boson nor a condensate.

The origin of the relation is transparent in terms of topological screening.  At $m_f=0$, at leading order in $1/N$ and for
momenta well below $m$ and $M$, where the local action~\eqref{eq:Stot-weak} holds, the correlator of the
topological charge density, Eqs.~\eqref{eq:2pt} and~\eqref{eq:QQ}, is
\begin{equation}
\langle QQ\rangle(p)=\chi_t^{\rm bos}-\frac{\chi_t^{\rm bos}\,m_{\eta'}^2}{p^2+m_{\eta'}^2}\,,
\end{equation}
and at zero momentum the $\eta'$ pole cancels the bosonic contact term:
\begin{equation}
\chi_t=\int d^2x\,\langle Q(x)Q(0)\rangle=0\,.
\end{equation}
The analogous cancellation in QCD, at leading order in $1/N_c$, reads
$\chi_{\rm QCD}=\chi_{\rm YM}-|\langle0|Q|\eta'\rangle|^2/m_{\eta'}^2=0$, and combined with the anomalous Ward
identity it gives the Witten--Veneziano relation.  Screening does not mean that local topological fluctuations are
absent, but that their integrated correlation cancels.  In both theories the vanishing of the full susceptibility in
the chiral limit, $m_f=0$ in our model, is exact, whereas its saturation by the $\eta'$ pole alone is a leading-order result,
in $1/N$ and in the local expansion here, in $1/N_c$ in QCD.

The theories differ in the operators that create the $\eta'$.  In both, the topological charge density $Q$ and the
axial current $J^0_{5\mu}$ couple to it, with matrix elements related by the anomalous Ward identity.  Unlike in QCD,
the pseudoscalar bilinear $\bar\psi i\gamma_5\psi$ does not create the $\eta'$ in our model at $m_f=0$,
$\langle0|\bar\psi i\gamma_5\psi|\eta'\rangle=0$.  This follows from the unbroken $SU(N_f)_L\times SU(N_f)_R$.
The vacuum, $Q$ and $J^0_{5\mu}$ are singlets of this group, and so is the $\eta'$ created by $Q$.  The bilinear
instead pairs opposite chiralities: $\bar\psi i\gamma_5\psi\propto\mathrm{Im}\Tr\Sigma$ and
$\Tr\Sigma\to\Tr(R\,\Sigma\,L^\dagger)$, which is invariant only for $L=R$.  It therefore has no singlet component
and cannot create the $\eta'$ from the vacuum.  For two flavours the bilinear creates the $\eta'$ only together with gapless flavour excitations, a
continuum starting at $m_{\eta'}$; for three or more flavours it also couples to the flavour continuum starting at
zero.  In QCD the spontaneous breaking removes this selection rule, and the bilinear creates the $\eta'$ directly.
The details are in Appendix~\ref{app:pole}.

The fermion mass couples the singlet to the non-singlet sector in QCD as well, where loops of the $\eta'$
correct the coefficient of the pion mass term by the relative amount
$-\tfrac13\,m_{\eta'}^2(4\pi f_\pi)^{-2}\ln(m_{\eta'}^2/\mu^2)$ for $N_f=3$, with $\mu$ the renormalisation scale of chiral perturbation theory, of order $\log N_c/N_c^2$~\cite{Kaiser:2000gs}.
In two dimensions the infrared enhancement of the singlet fluctuations turns this correction into the
multiplicative factor $(m_{\eta'}/M)^{\nu_m/N_gN_f}$ of~\eqref{eq:Mstar}.

The main lesson is that the resolution of the $U(1)$ problem, the Witten--Veneziano relation, the screening of
the topological susceptibility and the anomalous mass of the singlet are not tied to the spontaneous breaking of
continuous chiral symmetry or to a chiral condensate.  Our model realises all of them in a chirally symmetric theory
with an interacting conformal infrared fixed point.  The different realisation of chiral symmetry shows up instead in
the spectral properties of the fermion bilinears and in their coupling to the massive singlet: the
Witten--Veneziano relation does not require an $\eta'$ pole in the correlator of the pseudoscalar bilinear, and the
poles in the correlators of $Q$ and $J^0_{5\mu}$ are sufficient.  The model thus separates anomalous mass generation and topological
screening from spontaneous chiral symmetry breaking, revealing the more general physical content of the
Witten--Veneziano mechanism.

\section{The Two-Flavour Theory at $N_g=1$ and $g=0$}
\label{sec:twoflavour}
\label{sec:21}
\label{sec:amplitude}
\label{sec:unequal}

At $(N_f,N_g)=(2,1)$ and $g=0$ there is no generation sector and no four-fermion interaction, and the
light sector is that of the two-flavour Schwinger model, with the photon replaced by the induced photon of
coupling $e^2\equiv\pi m_{\eta'}^2/2=12\pi m^2/N$.  That model is known in detail~\cite{Coleman:1976uz,Smilga:1996pi,
Dempsey:2023gib,Cuomo:2026kmy}, and its $\theta$-dependent pion mass has been computed
numerically~\cite{Itou:2024psm}; this case is a check of the general results of
Sections~\ref{sec:intout}--\ref{sec:theta-light-sec} rather than a new result.

The light theory is $SU(2)_1$, a compact boson $\phi$ at the self-dual radius, and $\Tr g_f\propto\cos\sqrt{2\pi}\,\phi$
is the sine-Gordon perturbation $\cos(\beta_{\rm SG}\phi)$ of $\mathcal L=\tfrac12(\partial\phi)^2-2\mu\cos(\beta_{\rm SG}\phi)$,
of dimension $\beta_{\rm SG}^2/4\pi$; $\Delta=\tfrac12$ gives $\beta_{\rm SG}^2=2\pi$ and $\nu_m=\tfrac23$.  Since at $g=0$ the coefficient of the
deformation is given by abelian bosonisation, below, rather than by~\eqref{eq:wm}, hyperscaling gives
\begin{equation}
M_{\pi}\propto m_f^{2/3}\,m_{\eta'}^{1/3}\propto m_f^{2/3}\,m^{1/3}N^{-1/6}\,.
\label{eq:Mpi-21}
\end{equation}
Abelian bosonisation gives the coefficient of the deformation exactly at $g=0$ for every $N_f$; with the
singlet vertex normal-ordered at $m_{\eta'}$ and, since there is no scale $M$ at $g=0$, with $\Tr g_f$ in place of $M^{\Delta}\Tr g_f$, normalised as $\langle\Tr g_f(x)\Tr g_f^\dagger(0)\rangle=N_f|x|^{-2\Delta}$,
\begin{equation}
w_m=\frac1\pi\Bigl(\frac{e^{\gamma_{\rm E}}\,m_{\eta'}}{2}\Bigr)^{1/N_f}m_f\,,
\label{eq:wm-exact}
\end{equation}
with $\gamma_{\rm E}=0.5772\dots$ Euler's constant.  For $N_f=2$ the mass--coupling relation of the
sine-Gordon model~\cite{Zamolodchikov:1995xk} then gives
\begin{equation}
M_{\pi}=\kappa_M\,w_m^{2/3}\,,\qquad
\kappa_M=\frac{2\,\Gamma(\tfrac16)}{\sqrt\pi\,\Gamma(\tfrac23)}
\Bigl[\frac{\pi\,\Gamma(\tfrac34)}{\Gamma(\tfrac14)}\Bigr]^{2/3}=4.8276\,,\qquad
M_{\pi}=2.008\,e^{1/3}m_f^{2/3}\,,
\label{eq:Mpi-exact}
\end{equation}
with $e$ the gauge coupling of~\eqref{eq:photon-alpha}; this is the value of Refs.~\cite{Coleman:1976uz,Smilga:1996pi,Cuomo:2026kmy}.  The spectrum is that of sine-Gordon at
$\beta_{\rm SG}^2=2\pi$~\cite{Zamolodchikov:1978xm,Coleman:1976uz}: the soliton, antisoliton and first breather form the
triplet of mass $M_{\pi}$, the pion of the Schwinger model, and the second breather, of mass $\sqrt3M_{\pi}$, is the isosinglet; it crosses the $\eta'$
at $m_f/e\simeq0.15$~\cite{Cuomo:2026kmy}, outside the light regime.  The exact vacuum
energy~\cite{Destri:1990ps,Zamolodchikov:1995xk}, $E_{\rm sing}=-M_{\pi}^2/4\sqrt3$, fixes
\begin{equation}
a=\frac{1}{4\sqrt3}\,,
\label{eq:a-21}
\end{equation}
so that the general formulas of Sections~\ref{sec:hyper} and~\ref{sec:theta-light-sec} become explicit:
$M_{\pi}(\theta)=M_{\pi}|\cos(\theta/2)|^{2/3}$, $E_{\rm vac}(\theta)=-M_{\pi}^2|\cos(\theta/2)|^{4/3}/4\sqrt3$ and
$\chi_t=M_{\pi}^2/12\sqrt3$ for $M_{\pi}\ll m_{\eta'}$.

For unequal masses the deformation~\eqref{eq:deformation-theta} becomes
$-(w_m/m_f)\,\allowbreak\mathrm{Re}[e^{i\alpha}\Tr(\hat m\,g_f)]$ with $\hat m={\rm diag}(m_u,m_d)$.  With
$g_f=u_0\mathbf 1+i\,u_j\sigma_j$,
\begin{equation}
\begin{gathered}
\mathrm{Re}\bigl[e^{i\alpha}\Tr(\hat m\,g_f)\bigr]
=(m_u+m_d)\cos\alpha\;u_0-(m_u-m_d)\sin\alpha\;u_3
=\bar m(\alpha)\,(n_0u_0+n_3u_3)\,,\\
\bar m(\alpha)=\bigl|m_u+m_d\,e^{2i\alpha}\bigr|\,,
\end{gathered}
\label{eq:unequal}
\end{equation}
and the left rotation $g_f=V\tilde g$, $V=n_0\mathbf 1+i\,n_3\sigma_3$, a symmetry of the Wess--Zumino--Witten action,
gives
\begin{equation}
S_{\rm light}=S_{SU(2)_{N_g}}[\tilde g]-\frac{w_m\,\bar m(\alpha)}{2m_f}\int d^2x\,\Tr\tilde g\,.
\label{eq:aligned}
\end{equation}
\makeatletter\begingroup\protected@edef\@currentlabel{\getrefnumber{eq:aligned}}\label{eq:eta-pi-linear}\label{eq:eta-pi-mixing}\endgroup\makeatother
This holds for every $N_g$, with $\Tr\tilde g$ replaced by $M^{\Delta}\Tr\tilde g$ for $N_g>1$: at first order in the
masses the triplet is degenerate and $\theta$ and $m_u-m_d$
enter only through $\bar m(\alpha)$.  At $N_g=1$, $\bar m(\alpha)/2$ is the effective mass of
Ref.~\cite{Cuomo:2026kmy}, where the isospin splitting, of order $(m_u-m_d)^2/e^2$, and the phase diagram at
$\theta=\pi$ are worked out.

\section{The Physics at $\theta=\pi$}
\label{sec:theta-pi}
\label{sec:largeN}
\label{sec:crossover}
\label{sec:emergent}
\label{sec:align-cross}
\label{sec:pi-first}
\label{sec:pi-marginal}
\label{sec:theta-summary}

For $N_f=2$, at $\theta=\pi$ the branches $k=0$ and $k=-1$ of~\eqref{eq:Evac-light}, the latter equivalent to $k=N_g-1$, inherited from the large-$N$ bosonic
energy of Section~\ref{sec:topo}, have singlet phases
$\alpha=\pm\pi/N_gN_f$ and the same energy: for $N_g>1$ there are two degenerate vacua, exchanged by C.  C is discrete,
so its spontaneous breaking is allowed in two dimensions.  The branch $k$ has energy
$-aM_{\pi}^2|\cos((\theta+2\pi k)/N_gN_f)|^{2\nu_m}$, so at $\theta=\pi$ the two branches have opposite slopes and
$\partial E/\partial\theta$ jumps by
\begin{equation}
\Bigl|\Delta\frac{\partial E}{\partial\theta}\Bigr|_{\theta=\pi}
=\frac{4\nu_m\,a\,M_{\pi}^2}{N_gN_f}\Bigl[\cos\frac{\pi}{N_gN_f}\Bigr]^{2\nu_m-1}\sin\frac{\pi}{N_gN_f}
=2\pi\chi_t\Bigl[1+\mathcal O\bigl((N_gN_f)^{-2}\bigr)\Bigr]\,,
\label{eq:jump}
\end{equation}
with $\chi_t=2\nu_maM_{\pi}^2/(N_gN_f)^2$ of~\eqref{eq:tension-model}.  Equation~\eqref{eq:jump} holds at leading order in the light-mass
expansion and within the large-$N$ branch description.  The displayed relative corrections of order $(N_gN_f)^{-2}$ account for the
trigonometric expansion but not for corrections associated with the finite separation between $M_{\pi}$ and $m_{\eta'}$.  For $N_g>1$ the jump is nonzero:
the transition is first order, Dashen's phenomenon~\cite{Dashen:1970et}, with a jump of order
$M_{\pi}^2/(N_gN_f)^2\propto m_f^{2\nu_m}$ and not of order $m_f$.  This is the two-dimensional analogue of the
constraint that the mixed anomaly between CP at $\theta=\pi$ and the global symmetry places on the vacuum of
four-dimensional gauge theories~\cite{Gaiotto:2017yup}; for QCD the branches of the $\eta'$ potential, the breaking of CP at $\theta=\pi$ and a topological susceptibility with two curvatures in series are obtained semiclassically in Ref.~\cite{Hayashi:2024qkm}.  In the $N_f$-flavour Schwinger model the
same branches, $\cos[(\theta+2\pi k)/N_f]$, and the breaking of C at $\theta=\pi$ for $N_f\ge3$ are tied to a
mixed anomaly or a global inconsistency between C and the vector flavour symmetry, with $N_f=2$
exceptional~\cite{Misumi:2019dwq}, as in our case $N_g=1$.  Equation~\eqref{eq:jump} holds for $N_f=2$.

For $N_f\geq3$ we have no proof.  The two conjugate branches remain degenerate at $\theta=\pi$, by the evenness of the
universal function of Section~\ref{sec:hyper}; if they are the lowest-energy ones and their slopes do not vanish, the
transition is first order.

For $N_gN_f=2$, that is $(N_f,N_g)=(2,1)$, there is a single branch, and at $\theta=\pi$ its phases $\alpha=\pm\pi/2$, identified by the centre symmetry, are where the first-order
coupling $w_m\cos(\theta/2)$ vanishes.  At $g=0$ this is the two-flavour Schwinger model at $\theta=\pi$, solved
in Refs.~\cite{Dempsey:2023gib,Cuomo:2026kmy}: the marginal operator $J^a\bar J^a$ generated at order $m_f^2$ is
marginally relevant, and the soliton mass, which sets the gap, is exponentially small, $M_{\rm sol}\simeq0.9945\,m_f\exp(-A_se^2/m_f^2)$ with
$A_s\simeq0.111$, and there are two degenerate vacua with spontaneously broken C, which survive only for
$|m_u-m_d|^{2/3}e^{1/3}\lesssim M_{\rm sol}$.  At $N_g=1$ the four-fermion interaction reduces to the exactly marginal abelian Thirring interaction.  We choose its
coefficient to vanish, recovering the Schwinger model.  The case lies outside the
window $N_f\ll N_g$.  In this case the first-order transition is controlled by the marginally relevant deformation, and its
exponentially small discontinuity is not captured by Eq.~\eqref{eq:jump}.

Table~\ref{tab:theta} summarises the $\theta$ dependence.

\begin{table}[htb]
\centering
\begin{tabular}{lll}
\toprule
 & vacuum energy & $\chi_t$\\
\midrule
no fermions & $\tfrac12\chi_t^{\rm bos}\theta^2[1-\tfrac{27}{5}\theta^2/N^2+\dots]$ & $3m^2/\pi N$\\
$m_f=0$ & constant & $0$\\
$m_f\neq0$, $N_f=2$ & $-aM_{\pi}^2\max_k|\cos\frac{\theta+2\pi k}{N_gN_f}|^{2\nu_m}$ & $2\nu_maM_{\pi}^2/(N_gN_f)^2$\\
$N_g\to\infty$ & $-N_gN_f\frac{m_fM}{g}\max_{k\in\mathbb Z}\cos\frac{\theta+2\pi k}{N_gN_f}$ & $m_fM/(gN_gN_f)$\\
\bottomrule
\end{tabular}
\caption{The $\theta$ dependence.  With a fermion mass, $M_{\pi}\ll m_{\eta'}$ is assumed; leading light-mass order and
large-$N$ branches.}
\label{tab:theta}
\end{table}

In the chiral limit the vacuum energy does not depend on $\theta$ and the susceptibility vanishes, while
the curvature in $\theta_{\rm eff}$ gives the $\eta'$ its mass.  A fermion mass restores the $\theta$
dependence: for light fermions the vacuum energy and the susceptibility scale as $m_f^{2\nu_m}$, the $N_g$
branches restore the $2\pi$ periodicity, and at $\theta=\pi$ C is spontaneously broken for $N_f=2$ and $N_g>1$, and for $N_f\geq3$ only under the conditions stated above.  As $\Delta\to0$ the
classical cosine is recovered, with a susceptibility linear in $m_f$, and for heavy fermions the singlet phase
is frozen and the bosonic result~\eqref{eq:Ebos} returns.

\section{Conclusions}
\label{sec:conclusions}
\label{sec:qcd-theta}

We have worked out the anomaly, chiral-symmetry and $\theta$ sector of a fermionic $CP^{N-1}$ model with an attractive four-fermion interaction in
the window $2\le N_f\ll N_g$, $N_gN_f\ll N$.  Three results follow from integrating out the fundamental fields:
\begin{itemize}
    \item The singlet
pseudoscalar acquires the mass $m_{\eta'}^2=4\pi N_gN_f\chi_t^{\rm bos}=12N_gN_fm^2/N$, which is at once the
two-dimensional Witten--Veneziano relation and the Schwinger mass of the induced photon. 
\item The non-singlet
sector is, for $g>0$, the $SU(N_f)_{N_g}$ Wess--Zumino--Witten conformal field theory, with the level set by the number of
generations, and the chiral order parameter has dimension $\Delta=(N_f^2-1)/[N_f(N_g+N_f)]$: continuous chiral symmetry is unbroken, with no
condensate and no Goldstone boson, while for $N_g>1$, within the large-$N_g$ limit, the discrete axial symmetry $\mathbb Z_{N_g}$ is spontaneously broken at $m_f=0$, $\langle\det\Sigma\rangle\neq0$.  And $\theta$ is screened exactly in the chiral limit. 
\item A fermion mass is a
relevant deformation of the conformal theory, weak at short distances and growing towards the infrared: assuming a massive flow with a single light scale, it generates the single scale
$M_{\pi}\propto m_f^{1/(2-\Delta)}$, the vacuum energy and the topological susceptibility carry the non-integer
power $m_f^{2/(2-\Delta)}$, and there is no term linear in $m_f$.  These powers hold below the crossover mass
$m_f^\times$; above it the singlet does not decouple, $M_{\pi}\propto m_f^{1/(1+\Delta[h_g])}$ and $\chi_t\to\chi_t^{\rm bos}$, and the
large-$N$ and chiral limits do not commute, Section~\ref{sec:cross-order}. 
\end{itemize}   

For $N_f=2$ and $N_g>1$ there is, at leading order in the light mass and within the large-$N$ branch description, a
first-order C-breaking transition at $\theta=\pi$ with a jump of $2\pi\chi_t$, up to corrections of order $(N_gN_f)^{-2}$, and at $(N_f,N_g)=(2,1)$ the gap
at $\theta=\pi$ is exponentially small.  The tension between the $U(1)_A$ anomaly and the absence of C violation
at nonzero $\theta$, Section~\ref{sec:tension}, holds as in QCD although there is no condensate.  The model shows that the resolution of the $U(1)$
problem, the Witten--Veneziano relation and topological screening do not require spontaneous chiral symmetry
breaking or a condensate, Section~\ref{sec:QCD-comparison}.  Unlike in QCD, the pseudoscalar bilinear does not create the $\eta'$ at $m_f=0$, see
Appendix~\ref{app:pole}.

The dictionary between the model and QCD is collected in Table~\ref{tab:dictionary}.  The level of the
Wess--Zumino--Witten action is $N_g$ here and $N_c$ there; the singlet phase enters the effective angle with
coefficient $N_gN_f$ here and $N_f$ there, the divergences of the singlet axial currents being $2N_gN_fQ$ and
$2N_fq$, with $q$ the instanton density; and the physical angle is $\theta-N_g\arg\det m_f$ here and
$\theta-\arg\det m_q$ there.

\begin{table}[htb]
\centering
\begin{tabular}{lll}
\toprule
 & Fermionic $CP^{N-1}$ & QCD\\
\midrule
large-$N$ parameter & $N$ & $N_c$\\
level of the WZW term & $N_g$ & $N_c$\\
$\partial_\mu J^\mu_5$ & $2N_gN_f\,Q$ & $2N_f\,q$\\
physical angle & $\theta-N_g\arg\det m_f$ & $\theta-\arg\det m_q$\\
$m_{\eta'}^2$ & $4\pi N_gN_f\chi_t^{\rm bos}$ & $2N_f\chi_{\rm YM}/f_\pi^2$\\
$\eta'$ created by $\bar\psi i\gamma_5\psi$, zero mass & only with flavour states & yes\\
continuous chiral symmetry, zero mass & unbroken, conformal & broken\\
light non-singlet states & continuum from $s=0$ & $N_f^2-1$ pions\\
scale from the mass & $M_{\pi}\propto m_f^{1/(2-\Delta)}$ & $m_\pi\propto m_q^{1/2}$\\
$\chi_t$ & $\propto m_f^{2/(2-\Delta)}$ & $\propto m_q$\\
$\theta=\pi$, $N_f=2$ & first order & first order\\
\bottomrule
\end{tabular}
\caption{The fermionic $CP^{N-1}$ model and QCD.  Entries for the fermionic $CP^{N-1}$ model at leading order in the light mass and in $1/N$; the first-order
transition holds within the large-$N$ branch description.}
\label{tab:dictionary}
\end{table}

The row ``scale from the mass'' follows in both theories from one rule: a relevant deformation $h\,\mathcal O$ of
an infrared fixed point in $d$ dimensions, with $\mathcal O$ of dimension $\Delta_{\mathcal O}$, generates a single
scale $M\propto h^{1/(d-\Delta_{\mathcal O})}$.  In the model the fixed point is $SU(N_f)_{N_g}$ and
$\mathcal O=\mathrm{Re}\Tr g_f$, which gives~\eqref{eq:Mstar}.  In QCD the infrared fixed point is the Gaussian
theory of the $N_f^2-1$ Goldstone bosons.  With $U=\exp(i\sqrt2\,\pi^at^a/f_\pi)$, $\Tr(t^at^b)=\delta^{ab}$,
kinetic term $\tfrac{f_\pi^2}{4}\Tr(\partial_\mu U^\dagger\partial^\mu U)$ and $\Sigma_q=-\langle\bar qq\rangle$ per
flavour,
\begin{equation}
-m_q\Sigma_q\,\mathrm{Re}\Tr U=-N_fm_q\Sigma_q+\frac{m_q\Sigma_q}{f_\pi^2}\,\pi^a\pi^a+\mathcal O(\pi^4)\,.
\label{eq:qcd-mass-op}
\end{equation}
The first operator beyond the identity is $\pi^a\pi^a$, of dimension two, with coupling $m_q\Sigma_q/f_\pi^2$:
the rule gives $M_\pi^2\propto m_q$, and~\eqref{eq:qcd-mass-op} fixes the coefficient, $f_\pi^2M_\pi^2=2m_q\Sigma_q$, the
Gell-Mann--Oakes--Renner relation.  There it becomes exact in the chiral limit, while its analogue here is exact
only at large $N_g$, Section~\ref{sec:hyper}.  The power $\tfrac12$ of $m_q$ in QCD and the power $1/(2-\Delta)$ of $m_f$
here thus reflect the two fixed points: a Gaussian theory with a condensate, and an interacting conformal
theory without one.

The $\theta$ dependence has the same structure.  At large $N_c$ the vacuum energy of QCD with $N_f$
degenerate quarks is $N_fm_q\Sigma_q(1-\cos\alpha)+\tfrac12\chi_{\rm YM}(\theta-N_f\alpha)^2$~\cite{DiVecchia:1980yfw,Witten:1980sp},
which is~\eqref{eq:Seff-light} with $N_gN_f\to N_f$ and the light-sector energy replaced by the classical cosine.
For a heavy $\eta'$ its minimum is $-N_fm_q\Sigma_q\max_k\cos[(\theta+2\pi k)/N_f]$, with Dashen's transition at
$\theta=\pi$ and the axion potential obtained from $\theta\to a/f_a$~\cite{DiVecchia:2017xpu}.  In the model, for $N_f=2$, the
branch profile is $|\cos[(\theta+2\pi k)/N_gN_f]|^{2\nu_m}$, Eq.~\eqref{eq:Evac-light}, its branches are counted by $N_g$, reflecting the $N_g$ independent discrete axial sectors, and the axion mass inherits the non-integer power, $m_a^2=\chi_t/f_a^2\propto m_f^{2/(2-\Delta)}$.

The one qualitative difference is the realisation of chiral symmetry, and its four-dimensional analogue
is the conformal window.  For a number of flavours above the critical value the gauge theory flows to an
infrared fixed point~\cite{Caswell:1974gg,Banks:1981nn,Sannino:2004qp,Dietrich:2006cm,Seiberg:1994pq,Miransky:1998dh,Appelquist:1996dq} (see Ref.~\cite{Cacciapaglia:2020kgq} for a review, including lattice results), chiral symmetry is unbroken, and the
quark mass is a relevant deformation of dimension $3-\gamma_m$~\cite{Sannino:2008pz,DelDebbio:2010ze}, so that
\begin{equation}
M_{\pi}\propto m_q^{1/(1+\gamma_m)}\,,
\qquad\text{the analogue of}\qquad
M_{\pi}\propto m_f^{1/(2-\Delta)}\,,
\label{eq:window-analogy}
\end{equation}
with the mass anomalous dimension $\gamma_m$ in the role of $1-\Delta$.  The vacuum energy then scales as
$M_{\pi}^4$ and the topological susceptibility as $\chi_t\propto m_q^{4/(1+\gamma_m)}$~\cite{Bennett:2012ch,Aoki:2015aqa,Aoki:2016yrm,Arean:2016hcs},
and $\theta$ is screened exactly at $m_q=0$.  Two features of the
present model have no counterpart there: the singlet is gapped by the Schwinger mechanism of the induced
two-dimensional photon, through the susceptibility $\chi_t^{\rm bos}$ of the gapped $z$ sector, whereas in a
four-dimensional conformal gauge theory the gluons belong to the conformal sector and supply no independent
scale; in both the full $\chi_t$ vanishes at zero mass; and the fixed point is reached with no tuning, whereas the conformal window has to be entered by the
choice of matter content.  With these provisos the fermionic $CP^{N-1}$ model is an analytically controlled
version of $\theta$ physics in a chirally symmetric infrared, in the stated regimes: the $U(1)_A$ anomaly gaps the singlet while the
non-singlet sector stays conformal.

The lesson is that the $U(1)$--$\theta$ tension survives in an interacting conformal realisation of chiral
symmetry: the mass dependence of the curvature is fixed by the dimension of a relevant deformation rather than by a
condensate.  The generations give independent control of the chiral and the topological dynamics and separate
three mechanisms of mass generation, at $M$, $m_{\eta'}$ and $M_{\pi}$, and the large-$N_g$ limit connects the mass
exponents to those of QCD.  The vacuum structure at $\theta=\pi$ beyond the large-$N$ branch description is left
for future work.

\section*{Acknowledgments}

We thank Gilberto Colangelo, Gerald Dunne and Eliezer Rabinovici for interesting discussions.
The work of F.S.\ is partially supported by the Carlsberg Foundation,
Semper Ardens grant CF22-0922.

\appendix
\section{Spectral Properties of the Pseudoscalar Bilinear}
\label{app:pole}
At $m_f=0$ the $\eta'$ is a pole of the correlators of $Q$, Eq.~\eqref{eq:QQ}, and of the axial current
$J^0_{5\mu}$, Eq.~\eqref{eq:J50}, but not of the correlator of the pseudoscalar bilinear $\bar\psi i\gamma_5\psi$,
summed over flavour and generation indices as in Section~\ref{sec:CPN}, although the bilinear creates states
that contain the $\eta'$.  Both operators are flavour singlets, invariant under $SU(N_f)_V$, but only the axial
current, which pairs fermions of the same chirality, is invariant under $SU(N_f)_L\times SU(N_f)_R$; the
pseudoscalar bilinear pairs opposite chiralities.  The two statements on the $\eta'$ are compatible because a
pole and a continuum come from different states.

In the spectral representation of a two-point function, in the Euclidean signature used throughout, a
one-particle state of mass $m_{\eta'}$ created by the operator contributes the isolated pole
$|\langle0|\bar\psi i\gamma_5\psi|\eta'\rangle|^2/(p^2+m_{\eta'}^2)$.  A state of two or more particles has an
invariant mass that depends on their relative momentum and takes every value above the sum of their masses; it
contributes a continuum.  An isolated $\eta'$ pole therefore requires the bilinear to create the $\eta'$
alone.

By Eq.~\eqref{eq:Udef}, $\bar\psi i\gamma_5\psi\propto\mathrm{Im}\Tr\Sigma$, with $\Sigma=\rho\,\mathcal U$,
Eq.~\eqref{eq:Udef-unitary}.  Only the modulus has a value, $\Sigma^\dagger\Sigma=\rho^2=M^2$, while $\Tr\Sigma$ has
none, since $\langle\Tr g_f\rangle=0$.  Below $m_{\eta'}$ the bilinear is therefore represented by
\begin{equation}
\bar\psi i\gamma_5\psi\;\propto\;M\,\mathrm{Im}\bigl(e^{i\alpha}\Tr g_f\bigr)
=M\bigl(\sin\alpha\;\mathrm{Re}\Tr g_f+\cos\alpha\;\mathrm{Im}\Tr g_f\bigr)\,,
\label{eq:P-IR}
\end{equation}
a sum of products of a singlet and a flavour operator.  At $m_f=0$ the two sectors of~\eqref{eq:Stot}
decouple and the correlator factorises.  For $N_g>1$ we take the vacuum $\alpha=0$, selected by $m_f\to0^+$ at
$\theta=0$; the other vacua of the $\mathbb Z_{N_g}$ multiplet are obtained from it by axial rotations, which mix
$\bar\psi i\gamma_5\psi$ with $\bar\psi\psi$.  For $N_f=2$ the trace of an $SU(2)$ matrix is real and
\begin{equation}
\langle\bar\psi i\gamma_5\psi(x)\,\bar\psi i\gamma_5\psi(0)\rangle\;\propto\;
\langle\sin\alpha(x)\sin\alpha(0)\rangle\,\langle\Tr g_f(x)\Tr g_f(0)\rangle\,.
\label{eq:P-factor}
\end{equation}
The singlet factor contains the $\eta'$ propagator: for the Gaussian phase of~\eqref{eq:Stot},
\begin{equation}
\langle\sin\alpha(x)\sin\alpha(0)\rangle=|\langle e^{i\alpha}\rangle|^2\sinh\langle\alpha(x)\alpha(0)\rangle\,,\qquad
\langle\alpha(x)\alpha(0)\rangle=\frac{2}{N_gN_f}\,K_0(m_{\eta'}|x|)\,,
\label{eq:sin-sin}
\end{equation}
where the first term of the expansion of the sinh is the propagator of one $\eta'$ and the higher terms
are states of three or more.  The flavour factor is conformal, $\propto|x|^{-2\Delta}$, a continuum
starting at zero; it has no constant term, since $\langle\Tr g_f\rangle=0$.  The product in $x$ is a
convolution in $p$, and the $\eta'$ pole convolved with a continuum starting at zero is a continuum starting
at $m_{\eta'}$.  An isolated pole would require a constant term in the flavour factor,
\begin{align}
\langle\Tr g_f(x)\Tr g_f(0)\rangle&=|\langle\Tr g_f\rangle|^2+\dots
\nonumber\\
\Rightarrow\quad
\langle\bar\psi i\gamma_5\psi(x)\,\bar\psi i\gamma_5\psi(0)\rangle&\supset
|\langle\Tr g_f\rangle|^2\,\langle\sin\alpha(x)\sin\alpha(0)\rangle\,,
\label{eq:P-pole}
\end{align}
with residue proportional to $|\langle\Tr g_f\rangle|^2$, which vanishes at $m_f=0$: the bilinear creates the
$\eta'$ only together with flavour excitations.

For $N_f\geq3$ the trace is complex and the second term of~\eqref{eq:P-IR} contributes as well, with the
correlator $\langle\cos\alpha(x)\cos\alpha(0)\rangle\langle\mathrm{Im}\Tr g_f(x)\,\mathrm{Im}\Tr g_f(0)\rangle$.  Its
singlet factor tends to the constant $|\langle e^{i\alpha}\rangle|^2$, and this term is a continuum of flavour
states alone, created by the C-odd operator $\mathrm{Im}\Tr g_f$ of Eq.~\eqref{eq:real-split}, starting at zero.
There is again no isolated pole, for the same reason.

The vanishing of $\langle0|\bar\psi i\gamma_5\psi|\eta'\rangle$ follows from symmetry alone, without the
large-$N_g$ limit.  At $m_f=0$, $SU(N_f)_L\times SU(N_f)_R$ is unbroken and the vacuum is invariant.  The $\eta'$
is invariant as well, since it is created from the vacuum by $Q$ and by $J^0_{5\mu}$, which are invariant.  The
pseudoscalar bilinear is not: it is proportional to $\mathrm{Im}\Tr\Sigma$, and
$\Tr\Sigma\to\Tr(R\,\Sigma\,L^\dagger)$ is unchanged only for $L=R$.  Averaging the matrix element over
$SU(N_f)_L\times SU(N_f)_R$, which leaves the vacuum and the $\eta'$ unchanged, replaces the bilinear by its
invariant part, which is zero.  Hence $\langle0|\bar\psi i\gamma_5\psi|\eta'\rangle=0$.

At $m_f\neq0$, $\langle\mathrm{Re}\Tr g_f\rangle\neq0$, the flavour
factor acquires a constant term and the bilinear an $\eta'$ pole, with residue proportional to
$|\langle e^{i\alpha}\rangle|^2|\langle\mathrm{Re}\Tr g_f\rangle|^2$.  For $N_f=2$ the $\eta'$ is the lightest state odd
under $\alpha\to-\alpha$ at fixed $g_f$, that is under C combined with an isospin rotation, the G-parity of the
two-flavour Schwinger model~\cite{Coleman:1976uz}, and the pole is isolated; for $N_f\geq3$ the mass term couples $\alpha$ to $\mathrm{Im}\Tr g_f$,
Eq.~\eqref{eq:real-split}, and the $\eta'$, heavier than the C-odd flavour states, is a resonance.  In QCD the
chiral condensate plays the role of $\langle\mathrm{Re}\Tr g_f\rangle$, and the bilinear creates the $\eta'$ alone
already in the chiral limit, where the $\eta'$ is a resonance that decays into pions.  The results are collected
in Table~\ref{tab:P-pole}.  In all cases the $U(1)$ problem is solved by the pole of the correlators of $Q$ and of
$J^0_{5\mu}$, which does not require a pole of the pseudoscalar bilinear.

\begin{table}[htb]
\centering
\begin{tabular}{llll}
\toprule
 & states created & continuum from & $\eta'$ pole\\
\midrule
$N_f=2$, $m_f=0$ & $\eta'$ with flavour states & $m_{\eta'}$ & no\\
$N_f\geq3$, $m_f=0$ & also flavour states alone & $0$ & no\\
$N_f=2$, $m_f\neq0$ & also the $\eta'$ alone & above $m_{\eta'}$ & isolated\\
$N_f\geq3$, $m_f\neq0$ & also the $\eta'$ alone & of order $M_{\pi}$ & resonance\\
QCD, chiral limit & the $\eta'$ alone, and pions & $0$ & resonance\\
\bottomrule
\end{tabular}
\caption{States created by the pseudoscalar bilinear $\bar\psi i\gamma_5\psi$ and the resulting
spectrum of its correlator.  At $m_f=0$ the residue of the $\eta'$ pole is proportional to $|\langle\Tr g_f\rangle|^2=0$.}
\label{tab:P-pole}
\end{table}
The vanishing of $\langle0|\bar\psi i\gamma_5\psi|\eta'\rangle$ also follows from the axial Ward identities.  Under
$\Sigma\to e^{2i\beta}\Sigma$ the bilinear rotates as $\delta(\bar\psi i\gamma_5\psi)=-2i\beta\,\bar\psi\psi$, and the Ward identity of the
current of~\eqref{eq:anomaly}, integrated over the plane, gives at $m_f=0$, where the mass term drops out as
$m_f^{\nu_m\Delta}$,
\begin{equation}
N_gN_f\int d^2x\,\bigl\langle Q(x)\;\bar\psi i\gamma_5\psi(0)\bigr\rangle=\langle\bar\psi\psi\rangle\,,
\label{eq:WI-QP}
\end{equation}
exactly, and in QCD with $N_gN_f\to N_f$: there the condensate requires the bilinear to couple to the states created
by $Q$, while here the integral vanishes. The identity that gives this directly is the Ward identity of the non-singlet
axial currents.  They are free of anomalies and conserved at $m_f=0$, and since a continuous symmetry cannot
break spontaneously in two dimensions~\cite{Coleman:1973ci}, their charges annihilate the vacuum: in any
correlator the sum of the variations of the operators vanishes.  Under $L^\dagger=R=e^{i\beta^at^a}$ the
density $Q$ is invariant, while $\bar\psi t^a\psi$ (no sum) turns into $-i\,\bar\psi i\gamma_5\{t^a,t^a\}\psi$, whose
flavour-singlet part is $\frac{2}{N_f}\,\bar\psi i\gamma_5\psi$, the rest vanishing against $Q$ by $SU(N_f)_V$.  The
identity for the correlator of $\bar\psi t^a\psi$ with $Q$ is therefore
\begin{equation}
\bigl\langle\bar\psi i\gamma_5\psi(x)\;Q(0)\bigr\rangle=0\,,\qquad x\neq0\,,
\label{eq:WI-local}
\end{equation}
and every spectral weight of this correlator vanishes.  Since $Q$ creates the $\eta'$ from the vacuum, the vanishing
of the $\eta'$ contribution gives $\langle0|\bar\psi i\gamma_5\psi|\eta'\rangle=0$: an exact selection rule,
independent of the large-$N_g$ limit and of the dominance of the $\eta'$, which fails in QCD, where the vacuum is
not invariant.

\bibliographystyle{JHEP}
\bibliography{refs_for_lagrangian}

\end{document}